\documentclass[11pt,a4paper]{article}
\usepackage[utf8]{inputenc}
\usepackage[T1]{fontenc}
\usepackage{lmodern}
\usepackage[margin=2.6cm]{geometry}
\usepackage{amsmath,amssymb}
\usepackage{amsthm}
\newtheorem{theorem}{Theorem}
\newtheorem{proposition}{Proposition}
\theoremstyle{remark}
\newtheorem*{remark}{Remark}
\usepackage{graphicx}
\usepackage{xcolor}
\usepackage{tikz}
\usetikzlibrary{decorations.pathreplacing,shapes.geometric,arrows.meta}
\usepackage[font=small,labelfont=bf]{caption}
\usepackage{booktabs}
\usepackage{microtype}
\usepackage[colorlinks=true,linkcolor=blue!60!black,citecolor=blue!60!black,urlcolor=blue!60!black]{hyperref}

\definecolor{fuseone}{HTML}{2F6DB5}
\definecolor{fusetwo}{HTML}{E0782F}
\definecolor{fusethree}{HTML}{3F9A55}

\newcommand{\dd}{\mathrm{d}}

\title{\textbf{Quantum probabilities as a race of burning fuses}}
\author{Massimiliano Sassoli de Bianchi\\[4pt]
\small Center Leo Apostel for Interdisciplinary Studies, Brussels Free University\\
\small Krijgskundestraat 33, 1160 Brussels, Belgium\\
\small E-Mail: \href{mailto:msassoli@vub.ac.be}{msassoli@vub.ac.be}}
\date{December 4, 2026}

\begin{document}
\maketitle

\begin{abstract}
\noindent In quantum mechanics, the outcome of a measurement can in general only be predicted in probability, by means of the Born rule. We present a simple model of how such probabilities can arise. A measurement with $N$ possible outcomes is pictured as a race between $N$ fuses, lit at the same instant, the outcome being the one whose fuse burns out first. For a given measurement, the speeds at which the fuses burn are fixed by the state of the measured entity, and are numerically equal to the Born probabilities, whereas their lengths are state-independent random variables, reflecting the fluctuations of the interaction between the entity and the measuring apparatus. We show that if the lengths are independent and exponentially distributed, the race reproduces the Born rule exactly, and we use the picture to explain what, in a quantum measurement, depends on the state and what does not. For three or more outcomes, the exponential law is the only law of independent and identically distributed lengths with this property, whereas for two outcomes infinitely many other laws are possible, in parallel with what happens in Gleason's theorem. Requiring the probability law of the duration of the race to be independent of the state singles out the exponential law also for two outcomes. We also show that the race reproduces the conditional probabilities associated with the L\"uders rule, that the fuses can be recycled after a measurement, generalizing an update rule proposed by Schr\"odinger, and that the picture extends to infinitely many outcomes and to continuous spectra. The race is equivalent to the outcome-selection mechanism of the extended Bloch representation of quantum mechanics, of which it also describes the infinite-outcome limit.
\end{abstract}


\section{Introduction}
\label{sec:intro}

Consider a photon arriving on a polarizer, or a spin-$\frac{1}{2}$ entity entering a Stern-Gerlach apparatus. Even if all the photons, or all the spins, have been prepared in exactly the same way, they will not all produce the same outcome: some photons are transmitted and others are absorbed, some spins are deflected upwards and others downwards. Quantum mechanics does not tell us what will happen in an individual run of the experiment. It only tells us with which probability each outcome will occur. If an observable $A$ has the possible outcomes $a_1,\dots,a_N$, which we initially assume to be distinct and non-degenerate, with normalized eigenvectors $|a_1\rangle,\dots,|a_N\rangle$, and the entity is in the state $|\psi\rangle$, the probability of the outcome $a_j$ is given by the Born rule
\begin{equation}
p_j=|\langle a_j|\psi\rangle|^2
\label{eq:Born}
\end{equation}
(more generally, $p_j=\mathrm{Tr}(DP_j)$, where $D$ is the density operator of the state and $P_j$ is the projection onto the eigenspace associated with $a_j$, given by $|a_j\rangle\langle a_j|$ in the non-degenerate case). The state being normalized, the probabilities, as they must, add up to one: $\sum_jp_j= \sum_j \langle\psi |a_j\rangle\langle a_j|\psi \rangle=\langle\psi|\psi \rangle=1$, since $\sum_jP_j=\mathbb{I}$. 

The Born rule works extraordinarily well, but it is silent about where the probabilities come from. Broadly speaking, there are two attitudes one can take. The first is to consider them as irreducible: nature is intrinsically random, and there is nothing more to explain. The second is to consider them, like the probabilities of a game of dice, as the expression of a lack of knowledge about something that, if known, would allow us to predict the outcome. In the case of dice, what we do not know is not the state of the die itself, which is perfectly well known, but the details of the way it is thrown, which vary from one throw to the next in a way we do not control~\cite{Sassoli2013}. The so-called \emph{hidden-measurement approach}, proposed by Diederik Aerts in the eighties, applies the same idea to quantum mechanics: the missing knowledge is not about the state of the entity, which is assumed to be completely described by $|\psi\rangle$, but about the interaction between the entity and the measuring apparatus, which at each run is actualized in a way the experimenter does not control~\cite{Aerts1986}.

In the \emph{extended Bloch representation} (EBR) of quantum mechanics~\cite{AertsSassoli2014,AertsSassoli2016,AertsSassoli2017}, this idea takes a precise geometrical form: the state is a point particle in an abstract ball, the measurement is an elastic membrane which starts disintegrating at an unpredictable point, and the Born probabilities are calculated as ratios of volumes. This representation is powerful, but it requires one to visualize geometrical objects in spaces of many dimensions (for a non-degenerate measurement on a three-dimensional entity, the ball is already eight-dimensional), and when the number of outcomes becomes infinite, as is the case already for an electron in an atom, the volumes in question tend to zero, which has made the description of such measurements problematic~\cite{AertsSassoli2019}. However, a recent analysis of this limit has shown that, when the problem is properly renormalized, the membrane turns into a much simpler object: a collection of independent \emph{fuses}, lit at the same moment and burning at different speeds, the outcome being decided by the first fuse to burn out~\cite{Sassoli2026EBR}. It has also shown that this picture is not specific to the infinite limit, but describes exactly the same mechanism for any number of outcomes.

The purpose of this article is to present this picture on its own, as a self-contained model of a quantum measurement, without having to rely on the geometry of the EBR, and to use it to explain, in the simplest possible terms, how a quantum measurement produces its probabilities, what in it depends on the state of the entity, and what does not. The relation with the EBR, which is analyzed in detail in~\cite{Sassoli2026EBR}, will only be briefly recalled in the concluding section. For the sake of clarity, the mathematical details in the main text have been deliberately kept to a minimum, so that readers with varying levels of mathematical background can understand the model without unnecessary complications. For readers who are interested in exploring all the mathematical steps, the necessary proofs are included in the Appendix.

It should be stressed that the mathematics of the race model is not new. That the first of several independent exponential ``clocks'' to ring is the $i$-th one with a probability proportional to its rate is a classical result of probability theory, which underlies, for instance, Gillespie's algorithm for the stochastic simulation of chemical reactions~\cite{Gillespie1977}, the so-called Gumbel-max trick of machine learning~\cite{Maddison2014,Maddison2016,Huijben2022}, and the random-utility models of choice of mathematical psychology and econometrics~\cite{Luce1959,McFadden1974,Yellott1977}. In the foundations of quantum mechanics, on the other hand, the stochastic mechanisms proposed to explain the emergence of the Born rule have mostly been of a different kind. 
For example, in the dynamical reduction models, the weights of the different outcomes evolve like the fortunes of the players of a fair game, under the action of a noise whose effect depends on the state~\cite{Pearle1976,BassiGhirardi2003}. More recently, an objective collapse model that does not employ state-dependent stochastic terms has been proposed~\cite{Mertens2023}. A related but different approach has been proposed in a recent preprint by Guigues~\cite{Guigues2026}, in which a phenomenological coupling between quantum intensities and detector activation barriers leads to a race between thermally activated processes. 

The specific contribution of the present approach is the reading of the exponential race as a hidden-measurement mechanism, valid for any number of outcomes, in which the state-independent fluctuations of the measurement interactions are cleanly separated from the deterministic action of the state. We explore the consequences of this reading: the uniqueness of the exponential law under different requirements, the grouping of outcomes and its relation to the L\"uders rule, the possibility of recycling the fuses after a measurement, and the extension of the picture to infinitely many outcomes and to continuous spectra (see also~\cite{Sassoli2026EBR}).

The article is organized as follows. In Section~\ref{sec:apparatus}, we describe the fuse apparatus, and in Section~\ref{sec:fluctuate} we explain why the lengths of the fuses have to fluctuate. In Section~\ref{sec:exponential}, we introduce exponential fuses, and in Section~\ref{sec:Born} we show that they reproduce the Born rule. In Section~\ref{sec:state}, we discuss what depends on the state and what does not, and in Section~\ref{sec:why} we ask why the fuses must be exponential. Section~\ref{sec:grouping} is devoted to degenerate measurements and to what happens after the race, and Section~\ref{sec:infinite} to measurements with infinitely many outcomes, discrete or continuous. Section~\ref{sec:conclusion} contains some concluding remarks, including a brief description of the relation between the race and the EBR. The proofs are collected in the Appendix.

\section{The fuse apparatus}
\label{sec:apparatus}

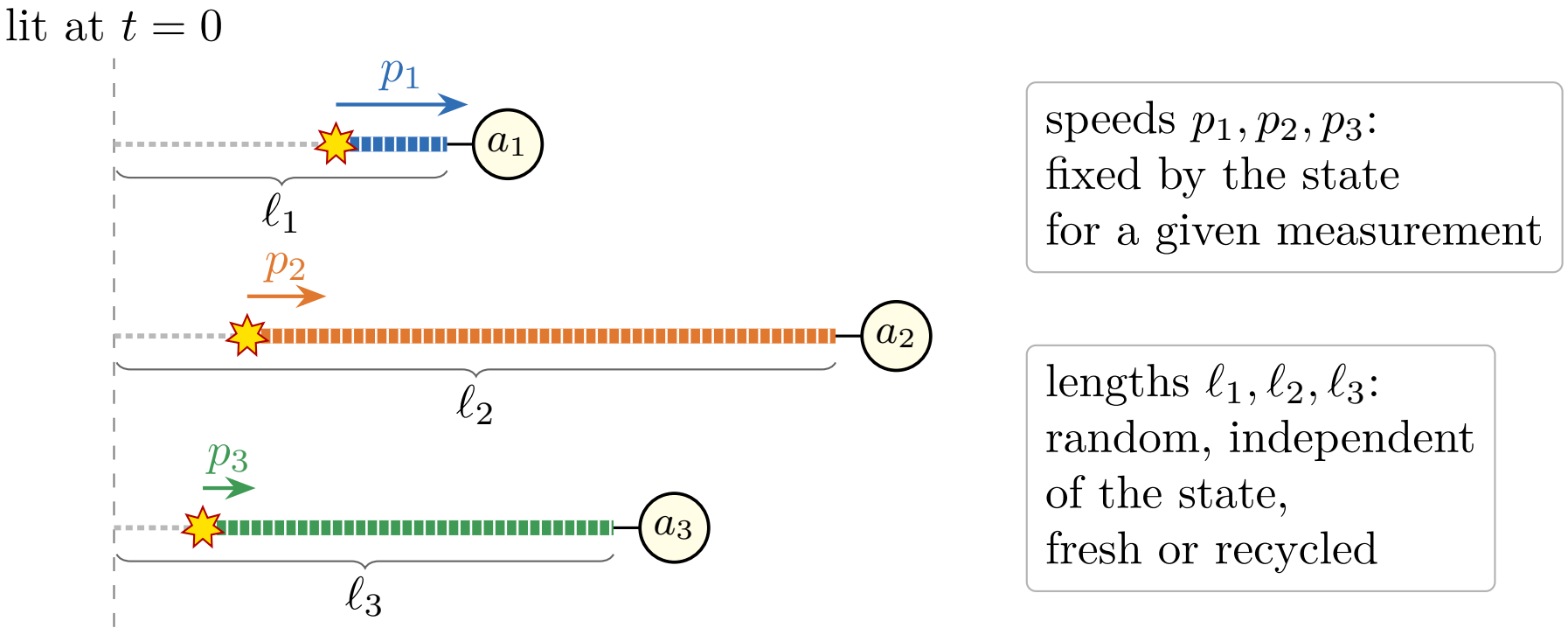
\begin{figure}[t]
\centering
\begin{tikzpicture}[x=1cm,y=1cm,>=Stealth]
  % realization of run 1 of Fig. 2: lengths 0.6, 1.3, 0.9; speeds 0.5, 0.3, 0.2; snapshot at t = 0.8
  \def\sc{4.2}
  \draw[gray,dashed] (0,-0.75) -- (0,3.55) node[above,black,font=\small] {lit at $t=0$};
  \foreach \idx/\len/\spd/\col/\yy in {1/0.6/0.5/fuseone/2.9, 2/1.3/0.3/fusetwo/1.45, 3/0.9/0.2/fusethree/0}{
    \pgfmathsetmacro{\burn}{\spd*0.8*\sc}
    \pgfmathsetmacro{\tot}{\len*\sc}
    \pgfmathsetmacro{\arr}{\spd*2.0}
    % ashes
    \draw[line width=1.1pt,gray!55,dash pattern=on 1.5pt off 1pt] (0,\yy) -- (\burn,\yy);
    % unburnt fuse
    \draw[line width=3.2pt,\col] (\burn,\yy) -- (\tot,\yy);
    \draw[line width=3.2pt,white,dash pattern=on 0.5pt off 2pt] (\burn,\yy) -- (\tot,\yy);
    % flame
    \node[star,star points=7,star point ratio=1.9,minimum size=9pt,inner sep=0pt,
          fill=yellow!85!orange,draw=red!70!black,line width=0.4pt] at (\burn,\yy) {};
    % speed arrow
    \draw[->,thick,\col] (\burn,\yy+0.3) -- ++(\arr,0) node[midway,above=-1pt,font=\small] {$p_{\idx}$};
    % lamp
    \draw[line width=0.6pt] (\tot,\yy) -- (\tot+0.2,\yy);
    \draw[fill=yellow!12,line width=0.7pt] (\tot+0.46,\yy) circle (0.26);
    \node[font=\footnotesize] at (\tot+0.46,\yy) {$a_{\idx}$};
    % length brace
    \draw[decorate,decoration={brace,mirror,amplitude=3pt},gray!80!black]
      (0.02,\yy-0.2) -- (\tot,\yy-0.2) node[midway,below=1pt,font=\small,black] {$\ell_{\idx}$};
  }
  % annotations
  \node[draw=gray!60,rounded corners=2pt,align=left,font=\small,inner sep=4pt,anchor=west]
    at (6.9,2.65) {speeds $p_1,p_2,p_3$:\\fixed by the state\\for a given measurement};
  \node[draw=gray!60,rounded corners=2pt,align=left,font=\small,inner sep=4pt,anchor=west]
    at (6.9,0.45) {lengths $\ell_1,\ell_2,\ell_3$:\\random, independent\\of the state,\\fresh or recycled};
\end{tikzpicture}
\caption{The fuse apparatus for a measurement with $N=3$ outcomes. The three fuses are lit at the same instant, at their left ends, and burn at the speeds $p_1=0.5$, $p_2=0.3$ and $p_3=0.2$ (arrows), which are the Born probabilities of the state. Their lengths $\ell_1,\ell_2,\ell_3$ (braces) vary at random from one run to the next. The burnt parts are shown as ashes, and the stars are the flames. The first lamp to light up gives the outcome. The snapshot is taken at the time $t=0.8$ of the run shown in Fig.~\ref{fig:burning}(a), in which the first fuse will burn out at $t=1.2$, and the outcome will be $a_1$.}
\label{fig:apparatus}
\end{figure}

Consider a measurement with $N$ possible outcomes $a_1,\dots,a_N$. We imagine that the measuring apparatus contains $N$ fuses, one for each outcome, the far end of the $j$-th fuse being connected to a lamp labeled $a_j$. At the beginning of the measurement, all the fuses are lit at the same instant, at their near ends. Each fuse burns at a constant speed and, when its flame reaches the far end, the corresponding lamp lights up. The first lamp to light up indicates the outcome: the apparatus registers it, and the race is over. What happens afterwards to the other fuses is of no importance for the selection of the outcome. The apparatus is illustrated in Fig.~\ref{fig:apparatus}, for $N=3$.

So, each fuse is characterized by two numbers: its length $\ell_j$ and the speed $v_j$ at which it burns. The $j$-th fuse burns out at the time
\begin{equation}
T_j=\frac{\ell_j}{v_j}
\label{eq:Tj}
\end{equation}
with $T_j=+\infty$ if $v_j=0$ and $\ell_j>0$. The outcome is $a_i$ if $T_i$ is the smallest of these times.\footnote{If several fuses share the minimum, an additional tie-breaking rule is needed. Such ties, however, have probability zero in the exponential model of Section~\ref{sec:Born}.} If we knew in advance all the lengths and all the speeds, we could therefore predict the outcome with certainty: there is nothing random in the race itself. Probabilities enter the picture because the lengths, as we will see, are not known in advance. More precisely, the model is specified by two rules, one for the speeds and one for the lengths.

\paragraph{Rule 1 (the speeds).} For a given measurement, the speeds are fixed by the state of the entity, and are numerically equal to the Born probabilities~(\ref{eq:Born}): $v_j=p_j$,  $j=1,\dots,N$. 

\medskip

\noindent In other words, the more the state ``resembles'' the eigenstate $|a_j\rangle$, the faster the $j$-th fuse burns. Since the Born probabilities add up to one, so do the speeds, which is a convenient choice of the unit of time: in deciding the winner of the race only the ratios of the speeds (and of the lengths) matter, and multiplying all of them by the same factor would only make the race faster or slower. Strictly speaking, a speed is a dimensional quantity, a length divided by a time, whereas a probability is a pure number. Therefore, it would be more accurate to write $v_j=v\,p_j$, where $v$ is an arbitrary constant speed, the same for all the fuses and independent of the state. But since the winner of the race only depends on the ratios of the burning times, $T_i/T_j=(\ell_i/\ell_j)(p_j/p_i)$, in which $v$ cancels out, its value plays no role, and we can choose the unit of time so that $v=1$. Similarly, as we will see in Section~\ref{sec:exponential}, the unit of length can be chosen so that the fuses have unit mean length. With these choices, lengths, speeds and times can all be taken as pure numbers.

\paragraph{Rule 2 (the lengths).} At each run of the measurement, a fresh set of fuses is used (we will see in Section~\ref{sec:grouping} that the fuses can also be recycled, without changing the statistics of the outcomes). Their lengths are random, independent of each other, all drawn from the same statistical law, which does not depend on the state of the entity, and the quantum Born rule is recovered when the law is exponential. 

\medskip

\noindent It is important to appreciate the division of labor between the two rules. The state of the entity has no influence on the lengths, and the lengths carry no information about the state. The state only acts on the speeds, and it does so in a deterministic way: two entities prepared in the same state and subjected to the same measurement produce fuses burning at exactly the same speeds. The fuses, of course, are not meant to be material objects inside a real apparatus. They are a way of representing the process through which the entity and the apparatus ``decide'' an outcome, and in particular the different ways in which their interaction can be actualized in a given run, which we will call, following the hidden-measurement literature, \emph{measurement interactions}. More precisely, the $N$-tuple $(\ell_1,\dots, \ell_N)$, describing the lengths of the fuses, is the measurement interaction that is actualized at each run of the measurement.

It is important to distinguish the role played here by the numbers $p_j$ from their usual probabilistic interpretation. In the race, they initially enter as deterministic parameters characterizing the relation between the state and the measurement context. Their interpretation as probabilities of actual outcomes emerges from the statistics of the lengths of the fuses. The model does not aim to derive the Hilbert-space expression of the Born rule from more elementary assumptions, but to explain how the numbers $p_j$ acquire their probabilistic meaning through individual measurement processes.

\begin{figure}[t]
\centering
\includegraphics[width=\textwidth]{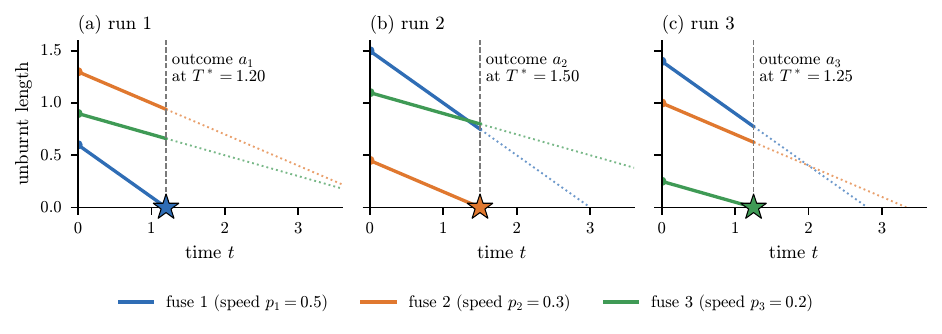}
\caption{Three runs of the race, for the same state, with Born probabilities $p_1=0.5$, $p_2=0.3$ and $p_3=0.2$. The unburnt length of each fuse decreases linearly from its initial value $\ell_j$ (dot), with slope $-p_j$. The race ends at the time $T^*$ at which the first fuse burns out (star), which determines the outcome. The dotted lines show how the other fuses would have continued to burn. The lengths are $(\ell_1,\ell_2,\ell_3)=(0.6,1.3,0.9)$ in (a), $(1.5,0.45,1.1)$ in (b) and $(1.4,1.0,0.25)$ in (c).}
\label{fig:burning}
\end{figure}

Figure~\ref{fig:burning} shows three runs of the same measurement, for the same state, with Born probabilities $p_1=0.5$, $p_2=0.3$ and $p_3=0.2$. For each fuse, the unburnt length is plotted as a function of time: it is a straight line, starting at the height $\ell_j$ and descending with a slope equal to $-p_j$, and the race ends when the first of these lines reaches the horizontal axis. In the first run, the fastest fuse wins, as one would naively expect. In the second run, the second fuse wins, because the first one happened to be particularly long. In the third run, the slowest fuse wins, because it happened to be very short.

\section{Fluctuating lengths}
\label{sec:fluctuate}

Suppose first that the lengths of the fuses do not fluctuate, i.e., that the same lengths $\ell_1,\dots,\ell_N$ are used at every run of the measurement. The burning times $T_j=\ell_j/p_j$ can then be calculated in advance, and we know, before the measurement is performed, which fuse will win the race. The outcome can be predicted with certainty from the state, and the measurement is a deterministic one, of the kind we are used to in classical physics. Note that there are infinitely many such deterministic measurements, one for each choice of the lengths: each choice divides the states into $N$ classes, according to which fuse wins, and the measurement simply reveals to which class the state belongs. The simplest example is that of fuses all having the same length, say $\ell_j=1$.\footnote{In the EBR, this corresponds to a membrane which always disintegrates at its center, which is also the center of the generalized Bloch ball~\cite{AertsSassoli2014}.}  The fastest fuse then always wins, and the outcome is always the one with the largest Born probability. If several fuses are the fastest, which only happens for exceptional states (for instance, $p_1=p_2>p_3$), the outcome can be fixed by an additional tie-breaking rule. Apart from such exceptional states, the statistics of such a deterministic measurement coincide with those of the corresponding quantum measurement only if one outcome has unit Born probability.

At the opposite extreme, suppose that the lengths fluctuate so wildly that, at each run, one of the fuses, chosen at random, has zero length, whereas the others have positive lengths. That fuse then burns out at the very instant the fuses are lit, whatever the speeds (we leave aside the limiting case of a fuse having both zero length and zero speed), and its lamp lights up. The outcome is again unpredictable, but its probabilities are those with which the different fuses are chosen to have zero length: they no longer depend on the state, and the measurement only reveals the fluctuations of the apparatus, and nothing about the entity. Measurements of this kind have been called \emph{solipsistic}~\cite{AertsSassoli2015a}.\footnote{For two outcomes, in the EBR, they correspond to an elastic band which can only break at its two end points.}

In a sense, quantum measurements lie between these two extremes. The lengths must fluctuate, in such a way that a slow fuse can sometimes win the race, by being short enough, but not so much that the state loses its influence on the outcome. How often a slow fuse wins depends on how the lengths fluctuate. To see what is required, let us consider the simplest case of a measurement with two outcomes. The first fuse wins if $T_1<T_2$, that is, if $\ell_1/p_1<\ell_2/p_2$, which is equivalent to $\ell_1p_2<\ell_2p_1$. Using $p_2=1-p_1$, this becomes
\begin{equation}
\frac{\ell_1}{\ell_1+\ell_2}<p_1
\label{eq:share}
\end{equation}
The number on the left-hand side is the \emph{share} of the first fuse in the total length of the two fuses: it is a random number between $0$ and $1$, which changes from one run to the next. The Born rule requires that the probability of the outcome $a_1$, i.e., the probability that this share is smaller than $p_1$, be equal to $p_1$, and this for every value of $p_1$ between $0$ and $1$. In other words, denoting by $s$ the share of the first fuse, we must have
\begin{equation}
P(s<x)=x,\quad 0\le x\le 1
\label{eq:uniform}
\end{equation}
This condition completely determines the statistics of the share. Indeed, the probability that $s$ lies in an interval $[a,b)$, with $0\le a<b\le 1$, is then $P(s<b)-P(s<a)=b-a$, i.e., the length of the interval. Two intervals of the same length thus have the same probability of containing the share, wherever they are located between $0$ and $1$. Thus, the share must be \emph{uniformly distributed} between $0$ and $1$, like the numbers produced by an ideal random number generator.

\section{Exponential fuses}
\label{sec:exponential}

Of course, in general, a statistical law of the lengths will not have the property (\ref{eq:uniform}). For instance, if the lengths are independently and uniformly distributed between $0$ and $1$, the point $(\ell_1,\ell_2)$ is uniformly distributed in the unit square, so that the probability of any condition on the two lengths is the area of the region of the square where it is satisfied. A simple calculation then shows that $P(s<x)\neq x$, for $x\neq 0, \frac{1}{2}, 1$.\footnote{The condition $s<x$, i.e., $(1-x)\,\ell_1<x\,\ell_2$, means that the point lies above the straight line $\ell_2=\frac{1-x}{x}\,\ell_1$, issued from the origin, with $\ell_1$ on the horizontal axis. For $0<x\le\frac{1}{2}$, the slope of the line is $\frac{1-x}{x}\geq 1$, hence the line meets the upper side of the square at $\ell_1=\frac{x}{1-x}$, and the region above it is a triangle of base $\frac{x}{1-x}$ and height $1$, so that $P(s<x)=\frac{x}{2(1-x)}$,  $0\le x\le\tfrac{1}{2}$. Except for $x=0$, $\frac{1}{2}$, we clearly have  $P(s<x)\neq x$. Similarly, $P(s<x)=1-\frac{1-x}{2x}$, for $\frac{1}{2}\le x\le 1$. This differs from~(\ref{eq:uniform}), except for $x=\frac{1}{2}$ and $1$.}

So, let us identify a law that obeys (\ref{eq:uniform}). Imagine a factory producing fuses in the following way. A very long fuse is unrolled from a spool, and a cutting machine, as each small piece of fuse of length $\dd x$ passes in front of it, cuts the fuse with a probability proportional to $\dd x$, say $\kappa\,\dd x$, independently of what it did before. What is the probability that the fuse produced in this way is longer than $x$? For this, the machine must not cut it along the whole length $x$. Dividing this length into $n$ small pieces of length $x/n$, for a sufficiently large $n$ the probability of not cutting any of them is $(1-\frac{\kappa x}{n})^n$, which for $n\to\infty$ tends to $e^{-\kappa x}$, by the very definition of the exponential function. Hence, the length $\ell$ of a fuse satisfies $P(\ell>x)=e^{-\kappa x}$. The constant $\kappa$, which is the cutting rate per unit length, only fixes the scale of the lengths: taking $1/\kappa$ as the unit of length, we can set $\kappa=1$, and we will do so in the following. Hence,
\begin{equation}
P(\ell>x)=e^{-x},\quad x\ge 0
\label{eq:exp}
\end{equation}

This is the \emph{exponential law}. The probability that the length lies between $x$ and $x+\dd x$ is
\begin{equation}
P(\ell>x)-P(\ell>x+\dd x)=e^{-x}-e^{-(x+\dd x)}=e^{-x}\big(1-e^{-\dd x}\big)\approx e^{-x}\,\dd x
\end{equation}
so that the probability density of the lengths is $\rho(x)=e^{-x}$: short fuses are frequent, long fuses are rare, but there is no upper bound to their length. Conversely, adding up the probabilities of all the lengths larger than $x$, we recover~(\ref{eq:exp}):
\begin{equation}
P(\ell>x)=\int_x^\infty e^{-y}\,\dd y=e^{-x}
\end{equation}
which for $x=0$ gives $P(\ell>0)=1$, i.e., the density is duly normalized. The mean length is
\begin{equation}
\langle\ell\rangle=\int_0^\infty x\,e^{-x}\,\dd x=\Big[-x\,e^{-x}\Big]_0^\infty+\int_0^\infty e^{-x}\,\dd x=1
\end{equation}
With our choice of the unit of length, the fuses thus have unit mean length (for a general $\kappa$, the mean length would be $1/\kappa$). 

The exponential law has a remarkable property, which will play a key role in the following. Consider a fuse that has already burned over a length $s$, and has not yet burned out. What is the probability that its remaining part is longer than $x$? It is the probability that $\ell>s+x$, given that $\ell>s$. Using $P(A|B)=P(A\cap B)/P(B)$, $P(B)>0$, we have: 
\begin{equation}
P(\ell>s+x\,|\,\ell>s)=\frac{P(\ell>s+x)}{P(\ell>s)}=\frac{e^{-(s+x)}}{e^{-s}}=e^{-x}
\label{eq:memoryless}
\end{equation}
This is the same as the probability that a new fuse is longer than $x$. In other words, a fuse that has partially burned is, as far as its remaining length is concerned, just like a new fuse: exponential fuses \emph{do not age}. In the factory picture, this is obvious: the cutting machine does not remember where it cut the previous time. This property is called \emph{memorylessness}, and the exponential law is the only law of positive and finite lengths that has it~\cite{Feller} (see Proposition~\ref{prop:memoryless} in the Appendix).

The exponential law is familiar in physics: it is the usual law of radioactive decay in the constant-rate regime. An unstable nucleus has, at every instant, the same probability of decaying during the next short time interval, however long it has already lived, so that its lifetime is exponentially distributed. The length of an exponential fuse is the analogue of the lifetime of a nucleus, the cutting machine playing the role of the decay process.

\section{The Born rule}
\label{sec:Born}

We now assume that the lengths $\ell_1,\dots,\ell_N$ of the fuses are independent random variables, all distributed according to the exponential law~(\ref{eq:exp}). Suppose that the race is in progress, at some time $t$, and that no fuse has burned out yet. During the next short time interval $\dd t$, the $j$-th fuse burns over a further length $p_j\,\dd t$. What is the probability that its end lies in this short piece, i.e., that the $j$-th fuse burns out during this interval? Thanks to memorylessness, the fact that the fuse has already burned for a time $t$ does not matter: its remaining part is just like a new fuse, and for a new fuse the probability that its end lies within the first piece of length $p_j\,\dd t$ is,  by~(\ref{eq:exp}), $P(\ell \leq p_j\,\dd t)=1-P(\ell >p_j\,\dd t)=1-e^{-p_j\dd t}\approx p_j\,\dd t$ (it is the probability that the cutting machine has cut this piece). So, at every instant of the race, the first-order probabilities that the different fuses burn out during the next short interval are $p_1\,\dd t$, $p_2\,\dd t$, $\dots$, $p_N\,\dd t$, respectively. The proportions of these probabilities remain the same throughout the race, whatever has happened before. Therefore, when the race finally ends, the probability that it is the $i$-th fuse that has burned out is simply
\begin{equation}
\frac{p_i}{p_1+p_2+\dots+p_N}=p_i
\label{eq:Born-race}
\end{equation}
which is the Born rule. 

A familiar analogy is that of a lottery that is drawn again and again until a winning ticket comes out, most of the tickets being unsold, and the $j$-th of $N$ players holding, at every draw, a number of tickets proportional to $p_j$: whatever the number of draws needed, the winner is the $j$-th player with probability $p_j$.

The same argument also gives the duration of the race. Since, to first order, the probability that some fuse burns out during the next short interval is $(p_1+\dots+p_N)\,\dd t=\dd t$, at every instant, the race behaves like a single exponential fuse burning at unit speed: the probability that it is still in progress at time $t$ is $e^{-t}$, and this is true for every state.

We can make the above reasoning more precise as follows. By~(\ref{eq:Tj}) and~(\ref{eq:exp}), the probability that the $j$-th fuse has not burned out at time $t$ is
\begin{equation}
P(T_j>t)=P(\ell_j>p_jt)=e^{-p_jt}
\label{eq:Tjlaw}
\end{equation}
so that, for $p_j>0$, $T_j$ is itself an exponential random variable, of mean $1/p_j$, and its probability density is $p_je^{-p_jt}$. If $p_j=0$, the fuse never burns out. 
The $i$-th fuse wins if it burns out at some time $t$, i.e., between $t$ and $t+\dd t$, while all the other fuses are still burning at that time. To first order in $\dd t$, the first event has probability $p_ie^{-p_it}\dd t$: it is the probability $e^{-p_it}$ that the $i$-th fuse is still burning at time $t$, multiplied by the first-order probability $p_i\,\dd t$ that it burns out during the next interval $\dd t$, which, by memorylessness, does not depend on $t$. Equivalently, it is the difference 
$P(t<T_i\leq t+\dd t)=P(T_i>t)-P(T_i>t+\dd t)=e^{-p_it}-e^{-p_i(t+\dd t)}\approx p_ie^{-p_it}\dd t$. The second event, corresponding to the other fuses still burning at time $t$, has probability, by independence, $\prod_{j\neq i}e^{-p_jt}=e^{-(1-p_i)t}$.
Multiplying these two probabilities, and summing over all the possible times $t$ at which this can happen, we obtain that the probability of outcome $a_i$ is
\begin{equation}
P(a_i)=\int_0^\infty p_ie^{-p_it}\,e^{-(1-p_i)t}\,\dd t=p_i\int_0^\infty e^{-t}\,\dd t=p_i
\label{eq:Born-integral}
\end{equation}
The duration of the race, i.e., the time $T^*$ at which the first fuse burns out, is larger than $t$ if all the fuses are still burning at time $t$, which has probability
\begin{equation}
P(T^*>t)=e^{-p_1t}\,e^{-p_2t}\cdots e^{-p_Nt}=e^{-(p_1+\dots+p_N)t}=e^{-t}
\label{eq:duration}
\end{equation}
Finally, if we only integrate from $u$ to $\infty$ in~(\ref{eq:Born-integral}), we obtain the probability that the outcome is $a_i$ \emph{and} the race lasts longer than $u$:
\begin{equation}
P(W=i,\,T^*>u)=p_ie^{-u}
\end{equation}
where $W$ denotes the index of the winning fuse. This is the product of the probability $p_i$ of the outcome and the probability $e^{-u}$ that the race lasts longer than $u$. In the language of probability theory, this means that the outcome and the duration of the race are \emph{independent}: knowing when the race ended gives no information whatsoever about which fuse won it. A formal statement of these results, which also covers the possibility of ties and of vanishing speeds, is given in Proposition~\ref{prop:race} of the Appendix.

\section{State dependence}
\label{sec:state}

For a fixed measurement context, and considering for the moment the fresh-fuse version of the model, we can now summarize the different ingredients of the race according to whether or not they depend on the state of the entity, and whether or not they are random (Table~\ref{tab:state}).

\begin{table}[ht]
\centering
\begin{tabular}{lll}
\toprule
 & depends on the state? & random? \\
\midrule
speeds $p_1,\dots,p_N$ & yes & no \\
lengths $\ell_1,\dots,\ell_N$ & no & yes \\
statistical law of the lengths & no & -- \\
outcome & yes & yes \\
duration $T^*$ of the race & yes & yes \\
statistical law of the duration & no & -- \\
\bottomrule
\end{tabular}
\caption{What, in the race, depends on the state, and what is random.}
\label{tab:state}
\end{table}

For a given measurement, the state enters the race only through the speeds, and it fixes them completely. There is no randomness in the way the state acts, and two entities in the same state produce exactly the same speeds. In the hidden-measurement interpretation of this picture, the state is not taken to be an incomplete description of the entity, to be supplemented by additional ``hidden variables'' belonging to it: the extra variables describe the measurement interactions. 

The lengths of the fuses are random, and are completely unrelated to the state. They do not belong to the entity, but to the measurement: a fresh set of fuses is used at each run, and their number depends on the measurement being performed, since there is one fuse for each of its outcomes. They describe the specific interaction between the entity and the apparatus which is actualized in a given run, and which the experimenter does not control. This is why they are called \emph{hidden} measurement interactions: not because they are unobservable in principle, but because they are not part of the specification of the experiment, in the same way as the precise way in which a die is thrown is not part of the specification of a game of dice. Since these hidden variables characterize the actualization of a measurement interaction, rather than a context-independent assignment of values to the observables, the model is explicitly contextual and does not satisfy the noncontextuality assumptions underlying the Kochen-Specker theorem~\cite{Bell1966,KochenSpecker1967}. In the case of composite entities, the race can describe a global measurement interaction, with one fuse for each joint outcome. It need not factorize into local races, and no claim of Bell locality is made~\cite{Bell1964}.

The time at which the race ends is random and, for fixed lengths, generally changes when the state changes. Its statistical law, however, does not depend on the state, and the duration is statistically independent of the outcome. An observer who could only see when a lamp lights up, but not which one, would learn nothing about the state of the entity.

It is worth observing that the Born rule, for a given projective measurement, makes no specific prediction about the time at which its outcome is produced: it tells us which outcomes can occur, and with which probabilities, but not when. Quantum mechanics can of course provide information about detection times when an appropriate dynamical model or a time-resolved measurement is specified. However, the treatment of time in quantum mechanics raises a number of subtle issues; see, e.g.,~\cite{Muga2008,Sassoli2012}. The time parameter of the race should not necessarily be identified with the physical time elapsed during an actual measurement. Such an identification would require additional assumptions about the dynamics of the measuring apparatus. The statistical law of the duration is the same for all states, in the common units specified in Section~\ref{sec:apparatus}, but the model does not fix the physical time scale of the race.

If the entity is in an eigenstate of the measured observable, say $|\psi\rangle=|a_i\rangle$, then $p_i=1$ and all the other speeds are zero: only the $i$-th fuse burns, and the others never do. The outcome is then $a_i$ with certainty, whatever the lengths of the fuses: the measurement simply reveals a property that the entity already possesses, as in a classical measurement. In the hidden-measurement interpretation of the race, in all other cases the outcome does not pre-exist the measurement: it is created during the race, by the combined action of the state, which fixes the speeds, and of the measurement interaction, which fixes the lengths. At the opposite extreme, if all the Born probabilities are equal, all the fuses burn at the same speed and the outcome is decided by the lengths alone: it is the shortest fuse that wins.

If the race models an ideal non-degenerate projective measurement, the entity is assumed to be left in the eigenstate $|a_i\rangle$ corresponding to the outcome. If the same measurement is repeated, only the $i$-th fuse burns, and the same outcome is obtained with certainty. In this sense, the race describes the indeterministic stage of the measurement, in which an outcome is selected, whereas the change of the state is a consequence of the selection: the entity is ``pulled'' towards the eigenstate whose fuse has won.\footnote{In the EBR, this is described by the contraction of an elastic membrane, which draws the point representing the state to the point representing the eigenstate~\cite{AertsSassoli2014}.}

\section{Why exponential fuses?}
\label{sec:why}

What happens if the lengths of the fuses are not distributed according to an exponential law? As we have seen in Section~\ref{sec:exponential} with the example of uniformly distributed lengths, the race does not, in general, reproduce the Born rule. In this section, we first consider a one-parameter family of laws which contains the exponential law as a special case, and which interpolates between the deterministic and the solipsistic measurements of Section~\ref{sec:fluctuate}. We then show that, for three or more outcomes, the exponential law is the only one reproducing the Born rule for independent and identically distributed lengths, whereas for two outcomes infinitely many other laws are possible. Finally, we give a second characterization of the exponential law, valid also for two outcomes.

\subsection{Beyond Born's rule}

\begin{figure}[t]
\centering
\includegraphics[width=0.94\textwidth]{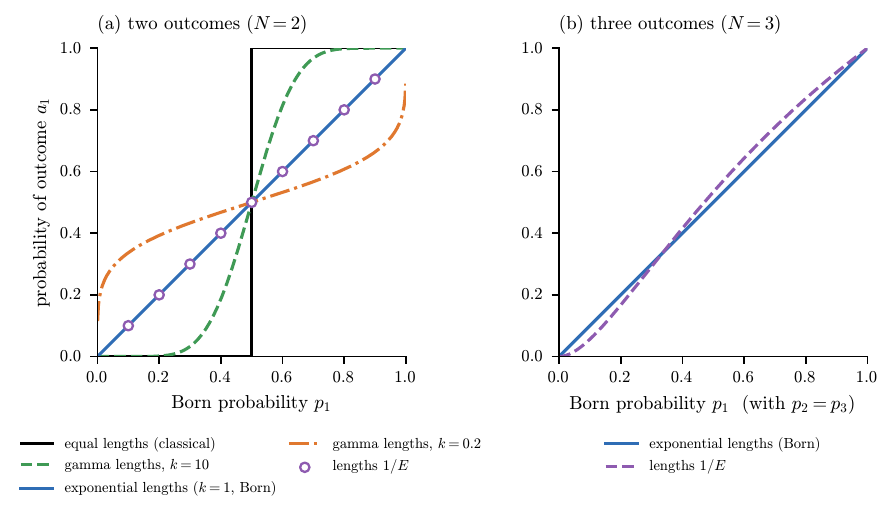}
\caption{Probability of the outcome $a_1$, as a function of the Born probability $p_1$, for different laws of the lengths of the fuses. (a) Two outcomes: lengths all equal (classical measurement), gamma-distributed lengths with shape parameters $k=10$, $1$ (the exponential law) and $0.2$, and lengths of the form $1/E$, with $E$ exponential. Only the exponential lengths and the lengths $1/E$ reproduce the Born rule (diagonal). (b) Three outcomes, for states with $p_2=p_3=(1-p_1)/2$: the lengths $1/E$ no longer reproduce the Born rule, whereas exponential lengths still do. The curves are calculated in the Appendix.}
\label{fig:otherlaws}
\end{figure}

Figure~\ref{fig:otherlaws}(a) shows the probability of the outcome $a_1$, as a function of the Born probability $p_1$, for a measurement with two outcomes and different laws of the lengths, belonging to the family of the so-called gamma distributions, whose probability density is
\begin{equation}
\rho_k(x)=\frac{x^{k-1}e^{-x}}{\Gamma(k)},\quad x>0
\label{eq:gamma}
\end{equation}
where $k>0$ is a shape parameter and $\Gamma(k)=\int_0^\infty x^{k-1}e^{-x}\dd x$ is Euler's gamma function, which ensures the normalization. The mean length is $k$ and its standard deviation is $\sqrt{k}$, so that the relative fluctuations of the lengths are of the order of $1/\sqrt{k}$. The probability of the outcome $a_1$ is then given by a regularized incomplete beta function, as shown in the Appendix.

For $k=1$, $\Gamma(1)=1$, and one recovers the exponential law. For large values of $k$, the relative fluctuations of the lengths around their mean value are very small, whereas for small values of $k$ they are very large. In the limit of vanishing relative fluctuations ($k\to\infty$), we obtain the classical, deterministic measurement of Section~\ref{sec:fluctuate}: the outcome $a_1$ is obtained with certainty if $p_1>\frac{1}{2}$, and never if $p_1<\frac{1}{2}$.\footnote{For $p_1=\frac{1}{2}$, the probability remains $\frac{1}{2}$ for all finite $k$, whereas the strictly equal-length model does not select a unique outcome.} When they fluctuate a little ($k=10$), the curve is smoothed out, but it remains much steeper than the Born rule: the measurement is ``less random'' than a quantum one. When they fluctuate a lot ($k=0.2$), the curve is flattened towards the value $\frac{1}{2}$: the measurement is ``more random'' than a quantum one, and resembles more and more the toss of a coin, which ignores the state. In the limit $k\to 0$, the share of the first fuse is almost always very close to $0$ or to $1$: at each run, one of the two fuses is negligibly short compared with the other, and wins the race for any fixed state with both speeds positive. We thus approach a solipsistic measurement, as described in Section~\ref{sec:fluctuate}, with probability $\frac{1}{2}$ for each outcome in the interior $0<p_1<1$.\footnote{At the endpoints $p_1=0,1$, only one fuse burns, and the outcome remains deterministic for every $k>0$. The convergence is therefore not uniform in $p_1$.} The Born rule, which corresponds to the diagonal, is obtained for $k=1$, i.e., for exponential fuses. 

The race thus contains a ``knob'', the amount of fluctuation in the measurement interaction, which allows one to go continuously from classical to quantum measurements, and beyond. Measurements of this intermediate kind, which are neither classical nor quantum, have been studied in detail within the hidden-measurement approach; see~\cite{AertsSassoli2014,AertsSassoli2015a} and references cited therein.

\subsection{The two-outcome exception}

Are exponential fuses the only ones reproducing the Born rule? For two outcomes, the answer is negative. As we have seen in Section~\ref{sec:fluctuate}, all that is required in this case is that the share $\ell_1/(\ell_1+\ell_2)$ of the first fuse be uniformly distributed between $0$ and $1$, and there are infinitely many laws with this property. An example is given by the lengths $\ell_j=1/E_j$, where $E_1$ and $E_2$ are independent exponential variables. Indeed, the share of the first fuse is then
\begin{equation}
\frac{E_1^{-1}}{E_1^{-1}+E_2^{-1}}=\frac{E_2}{E_1+E_2}
\end{equation}
which is the share of the second fuse in a pair of exponential fuses, hence uniformly distributed on $(0,1)$ (Sections~\ref{sec:fluctuate} and~\ref{sec:Born}). These fuses, which are very different from exponential ones (their mean length is infinite), reproduce the Born rule for all the measurements with two outcomes [circles in Fig.~\ref{fig:otherlaws}(a)]. However, they no longer reproduce the Born rule for all states when there are three outcomes [Fig.~\ref{fig:otherlaws}(b)]. These fuses also lose another property of exponential fuses: the statistical law of the duration of the race now depends on the state, since the probability that no fuse has burned out at time $t>0$, for $p_1,p_2>0$, is $\big(1-e^{-1/(p_1t)}\big)\big(1-e^{-1/(p_2t)}\big)$. More generally, one can show that, for three or more outcomes, if the fuses are independent and have the same law, and the race reproduces the Born rule for all the states, then the lengths are necessarily exponential, up to the choice of the unit of length (Theorem~\ref{thm:unique} in the Appendix). Mathematically, this result is essentially a version of a theorem proved by Yellott in 1977 in the context of mathematical psychology~\cite{Yellott1977}, to which we will come back in Section~\ref{sec:conclusion}.

Without going into the proof, it is possible to understand why a third outcome makes such a difference. Consider a measurement with three outcomes, and look at the race from the viewpoint of the first fuse. It must win with probability $p_1$, whatever the way in which the remaining probability $1-p_1$ is shared between the other two outcomes. From its viewpoint, the second and the third fuse act together as a competitor, which burns out when the first of the two burns out, and this pair must therefore compete, as far as the probability of winning is concerned, like a single fuse burning at the speed $p_2+p_3$, \emph{however this total speed is shared between them}.  Here the Born rule directly requires equivalence only in terms of the probabilities of winning, not of the laws of the burning times. This is a very strong requirement, which, as we will see in Section~\ref{sec:grouping}, exponential fuses satisfy. With two outcomes, on the other hand, there is no third party, and the requirement does not arise.

This exceptional character of two-outcome measurements is reminiscent of Gleason's theorem~\cite{Gleason1957}, according to which normalized, noncontextual, additive probability assignments to projectors in a Hilbert space of dimension three or greater must have the Born form, whereas in dimension two the corresponding constraints admit other solutions. The two results are distinct, but there is a mathematical analogy: the constraints for two alternatives allow compensating contributions, whereas the constraints involving three alternatives lead to an additive functional equation (see~\cite{SassoliGleason} and the proof of Theorem~\ref{thm:unique}).

The uniqueness of the exponential law concerns independent and identically distributed lengths. If independence is dropped, one can take a uniformly distributed point $(\lambda_1,\dots,\lambda_N)$ on the standard simplex and set $\ell_j=R\lambda_j$, with any positive finite common factor $R$ (even a constant). The factor $R$ need not be independent of the vector $(\lambda_1,\dots,\lambda_N)$. The winner is unaffected by $R$, and the Born rule is still recovered, as explained in footnote~\ref{fn:EBR} of Section~\ref{sec:conclusion}. In fact, uniformity of the normalized lengths is necessary as well as sufficient for reproducing the Born rule for all normalized speeds, since the ratios to any one of the lengths determine their normalized proportions (see Step 1 of the proof of Theorem~\ref{thm:unique}, which does not require independence).

\subsection{A temporal characterization}

The exceptional character of two-outcome measurements disappears if we require not only the Born rule, but also that the statistical law of the duration of the race be independent of the state. In fact, the latter condition alone is sufficient. To see this, let $G(x)=P(\ell>x)$ be the survival function of the lengths, assumed independent and identically distributed. For two fuses burning at speeds $p$ and $1-p$, the probability that neither has burned out at time $t$ is $G(pt)G[(1-p)t]$. If this probability does not depend on $p$, it must equal its value $G(t)$ when $p=1$, i.e., when only one fuse burns. Putting $x=pt$ and $y=(1-p)t$, we obtain
\begin{equation}
G(x)G(y)=G(x+y),\quad x,y\ge 0
\end{equation}
This is exactly the equation expressing memorylessness, and its only solution for positive and finite lengths is the exponential law (Proposition~\ref{prop:memoryless}). The argument also applies to any fixed number $N\ge 2$ of fuses, by considering states for which at most two speeds are nonzero (Proposition~\ref{prop:duration} in the Appendix). Thus, under the assumption of independent and identically distributed lengths, state-independence of the statistical law of the duration already implies the Born rule, for any finite number of outcomes. This is an additional structural property of the race, not a requirement imposed by the Born rule itself.

\section{Grouping and recycling}
\label{sec:grouping}

Let us now explore two further properties of exponential fuses: the possibility of grouping them into bundles, in the description of degenerate measurements, and the possibility of recycling them after each race, in the description of successive measurements.

\subsection{Degenerate measurements}

Suppose now that the apparatus is unable to distinguish between the outcomes $a_1$ and $a_2$, for instance because the corresponding lamps are replaced by a single one, which lights up when either of the two fuses burns out. At the level of outcome statistics, this is what is called a \emph{degenerate} (or coarse-grained) measurement. In the race, the common lamp lights up when the first of the two fuses burns out, and the probability that this has not yet happened at time $t$ is 
\begin{equation}
e^{-p_1t}\,e^{-p_2t}=e^{-(p_1+p_2)t}
\end{equation}
which is exactly the probability that a single exponential fuse, burning at the speed $p_1+p_2$, has not yet burned out. In other words, a bundle of exponential fuses is equivalent to a single exponential fuse, whose speed is the sum of their speeds. Hence, the probability of the coarse outcome ``$a_1$ or $a_2$'' is $p_1+p_2$, as it should be, and the coarse measurement is itself a race of exponential fuses, one for each of its outcomes.\footnote{The equivalence established above is a statistical one. Suppose, however, that we wish to replace a group of fuses by a single effective fuse in such a way that, for any given realization of their lengths, the outcome of the race remains unchanged. A natural way to achieve this is to require that the effective fuse burn out at the same time as the first fuse in the group. For a block $I$ with total speed $P_I=\sum_{j\in I}p_j>0$, one can preserve its burning time in each individual realization by defining an effective length $ \ell'_I=P_I\min_{j\in I}\frac{\ell_j}{p_j}$. Although its law is exponential and independent of the state, 
its value in general depends on the state through the relative speeds $p_j/P_I$ within the block. Grouping in this way therefore does not define a state-independent transformation of the lengths that preserves the individual outcome for all states. Note that blocks of zero total speed can simply be omitted from the race.}

Moreover, given that the common lamp has lit up, the fuse that has burned out is the first one with probability $p_1/(p_1+p_2)$, and the second one with probability $p_2/(p_1+p_2)$, whatever the time at which this happened. These are precisely the probabilities that a subsequent measurement, able to distinguish $a_1$ from $a_2$, would give if performed on the state of the entity after the coarse measurement, as described by the projection postulate (the so-called L\"uders rule). Here too, memorylessness is at work: the race within the bundle can be thought of as starting afresh at any time, as if nothing had happened before. A race between outcomes is thus, at the same time, a race between groups of outcomes, each group acting as a single fuse whose speed is its total Born probability.

This establishes compatibility with the conditional outcome probabilities associated with the L\"uders rule, not a derivation of the L\"uders state transformation itself. The latter also requires the preservation of coherences within the selected eigenspace. Merely performing a finer measurement and ignoring which fine outcome occurred need not preserve these coherences. For example, the projection of a coherent superposition $(|a_1\rangle+|a_2\rangle)/\sqrt{2}$ onto the subspace spanned by $|a_1\rangle$ and $|a_2\rangle$ leaves it unchanged, whereas resolving the two outcomes and then discarding the record produces an incoherent mixture. The two procedures can therefore be distinguished by subsequent measurements within this subspace. In the EBR, the state transformation is accounted for by the complete state-transition mechanism.

This additivity of the speeds is a specific property of exponential fuses among the independent and identically distributed lengths considered here. For other laws, a bundle of two fuses need not behave as a single fuse of the same kind, or may behave as a fuse whose speed depends on how the total speed is shared between them. This illustrates the rigidity discussed in Section~\ref{sec:why}. The formal statement of the results of this subsection is given in Proposition~\ref{prop:grouping} of the Appendix, followed by an example of fuses whose speeds do not add up.

\subsection{Successive measurements}

In the fresh-fuse version of the hidden-measurement model, the fuses are consumed by the measurement, in the sense that a new set of fuses, i.e., a new set of measurement interactions, is used at each run. One may however wonder whether the fuses could be carried by the entity itself, as additional hidden variables accompanying its state from one measurement to the next. This is the path that was initially explored during the development of quantum mechanics, in an attempt to elucidate the origin of quantum probabilities, which subsequently gave rise to numerous no-go theorems. And in fact, a difficulty arises immediately: after a race, the original lengths of the losing fuses are no longer typical, since we know that each of them was longer than the length it burned during the race. If these original lengths were reused without adjustment, the next measurement would not in general obey the Born rule.

Memorylessness offers a simple way out. Replace the fuse that has burned out by a new fuse, whose length is the duration $T^*$ of the race, and keep the unburnt parts of all the other fuses:
\begin{equation}
\ell'_i=T^*,\quad \ell'_j=\ell_j-p_jT^*,\ j\neq i
\label{eq:update}
\end{equation}
where $a_i$ is the outcome. By memorylessness, the unburnt parts are distributed as new fuses, and we have seen that $T^*$ is exponential and independent of the outcome. One can then show that the new lengths are again independent exponential variables, whatever the outcome 
(Proposition~\ref{prop:update} in the Appendix): a measurement does not consume the randomness of the fuses, it only redistributes it (note also that the total length is conserved, since $\ell_i=p_iT^*$). 

For two outcomes, the normalized version of rule~(\ref{eq:update}) reduces exactly to the update rules proposed by Schr\"odinger in an unpublished manuscript of 1944-45, recently brought to light by Del Santo~\cite{DelSanto2026}, in which a hidden variable carried by each photon is updated after its interaction with a polarizer, so as to reproduce Malus' law also for successive polarizers. Schr\"odinger's manuscript gives the update rules for both transmitted and reflected photons (the latter is explicitly given in Appendix A of~\cite{DelSanto2026}, which reproduces the manuscript), and the present rule generalizes them to any finite number of outcomes.

For successive measurements with the same number of outcomes, the recycling procedure reproduces the same outcome statistics as the fresh-fuse procedure, provided the appropriate quantum state update is implemented and the subsequent measurement contexts and the reassignments (permutations) of the fuses are fixed independently of their hidden lengths and observed durations, though they may depend on the history of recorded outcomes. This follows by conditioning successively on the outcome history: after each race the updated lengths are again independent unit-mean exponential variables, conditional on that history. The two procedures do not, however, in general produce the same joint statistics of the durations of successive races. If an ideal non-degenerate measurement is immediately repeated, with the same assignment of fuses and the same time scale, the only fuse that burns in the second race is the one that won the first one, whose updated length is precisely the duration of the first race. The two durations are therefore identical, whereas they would be independent with fresh fuses. Whether this distinction has physical significance depends on how the time parameter of the race is related to physical measurement times.

To reuse the fuses in a different measurement, they must be assigned to its outcomes, which requires a contextual choice. If the number of outcomes changes, an additional rule is required to adapt the number of fuses. This does not logically exclude attributing a hidden vector to the entity and supplementing it with contextual assignment rules, but it makes the attribution of the hidden variables to the measurement interactions a particularly natural option.

\section{Infinite races}
\label{sec:infinite}

Many observables have infinitely many possible outcomes, like the energy of a harmonic oscillator, or the number of photons in a mode of the electromagnetic field. The race has no difficulty with this situation: there are now infinitely many fuses, burning at the speeds $p_1,p_2,p_3,\dots$, which still add up to one. The probability that no fuse has burned out at time $t$ is still $e^{-t}$, so that the race ends with certainty, and the argument of Section~\ref{sec:Born} still gives the probability $p_i$ for the outcome $a_i$, even if infinitely many of these probabilities are different from zero, and each of them can be arbitrarily small.

The race even has something to say about which sequences of speeds define normalizable outcome distributions. Suppose that the infinitely many fuses all burned at the same speed, as would be the case for a ``maximally mixed state'' giving the same probability to all the outcomes, which does not exist in infinite dimension, since infinitely many equal probabilities cannot add up to one. The winner would then be the shortest fuse. But among infinitely many independent exponential fuses there is no shortest one: whatever the length $x>0$, there is a fuse shorter than $x$ with certainty (since the probability that $n$ fuses are all longer than $x$ is $e^{-nx}$, which tends to zero as $n$ increases). There is no first fuse to burn out: the burning times accumulate arbitrarily close to zero, without any of them being equal to zero. More generally, one can show that the race produces an outcome exactly when the speeds, multiplied by a suitable factor, can be made to add up to one, i.e., exactly when they can define a normalized probability distribution for the outcomes of the given measurement (Proposition~\ref{prop:infinite} in the Appendix, see also~\cite{Sassoli2026EBR}). The second characterization of exponential lengths given in Section~\ref{sec:why} also applies to countably infinite races, defining the duration as the infimum of the burning times: necessity follows by considering normalized speed vectors with at most two nonzero entries, and sufficiency follows from Proposition~\ref{prop:infinite} (up to a common scale factor in the lengths).

Consider now the measurement of the position of a particle in a box of length $L$, for which the outcomes form a continuum, and the Born rule gives a probability density $|\psi(x)|^2$: the probability of finding the particle between $x$ and $x+\dd x$ is $|\psi(x)|^2\dd x$. Let us divide the box into $N$ small cells of width $\epsilon=L/N$, and consider the measurement whose outcomes are ``the particle is in the $j$-th cell.'' Its Born probabilities are $p_j=\int_{\text{cell }j}|\psi(x)|^2\dd x\approx\epsilon\,|\psi(x_j)|^2$ for a continuous density and sufficiently small cells, where $x_j$ is the center of the $j$-th cell, and it can be described by a race of $N$ exponential fuses, one per cell.

\begin{figure}[t]
\centering
\includegraphics[width=0.94\textwidth]{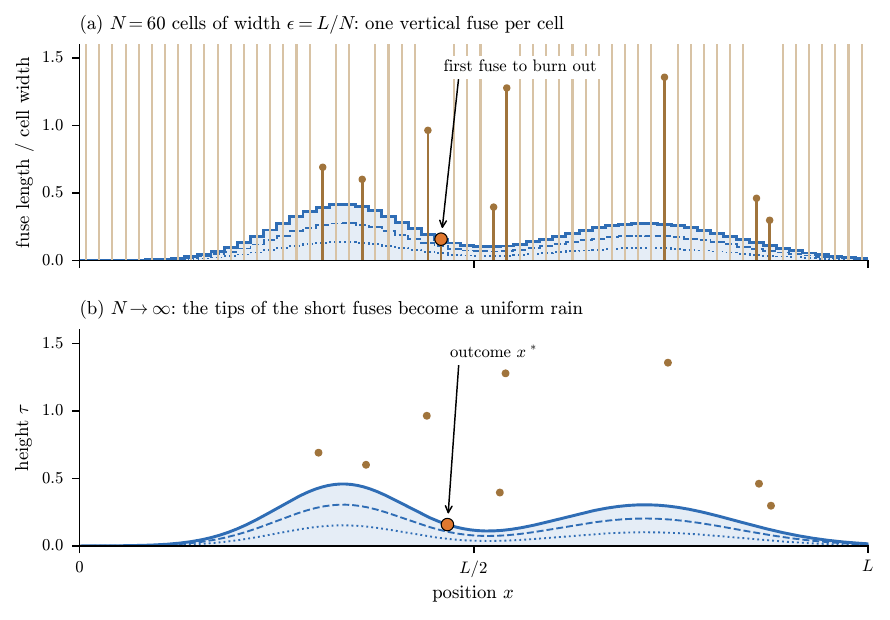}
\caption{Measurement of the position of a particle in a box of length $L$, with probability density $|\psi(x)|^2$ (here a superposition of two bumps). (a) The box is divided into $N=60$ cells, each with a vertical exponential fuse whose height $\tau_j$ is its length divided by the width $\epsilon$ of the cells. Most fuses are much taller than the frame of the figure (light lines). The flames rise at the speeds $p_j/\epsilon$, forming a staircase profile which has the shape of the Born density, shown at two earlier times (dotted and dashed) and at the time at which it reaches the first fuse tip (solid), which determines the outcome. (b) In the limit $N\to\infty$, the tips of the short fuses form a uniform Poisson rain, and the outcome $x^*$ is the position of the first point touched by the rising profile $u\,|\psi(x)|^2$. The fuses in (a) have been constructed from the rain in (b), by taking as the tip of each fuse the lowest point of the rain above its cell (which gives independent exponential lengths), and in this realization the cell selected in (a) contains the point selected in (b).}
\label{fig:rain}
\end{figure}

When the cells become smaller and smaller, the speeds become tiny, and most of the fuses take an extremely long time to burn out: only the exceptionally short ones, whose length is of the order of $\epsilon$, have a chance of winning. It is then natural to measure the lengths in units of the width of the cells, i.e., to consider the numbers $\tau_j=\ell_j/\epsilon$, and to picture each fuse standing vertically on its cell, with height $\tau_j$, lit at its base. In these units, the flame of the $j$-th fuse climbs at the speed $p_j/\epsilon\approx|\psi(x_j)|^2$, so that at time $u$ it has reached the height $u\,|\psi(x_j)|^2$. All together, the flames thus form a \emph{profile} $u\,|\psi(x)|^2$, which has the shape of the probability density and rises uniformly from the bottom of the box as time passes. The first fuse to burn out is the one whose tip is the first to be reached by the rising profile [Fig.~\ref{fig:rain}(a)].

In the limit $N\to\infty$, most of the fuses become infinitely tall, but the tips of the short ones form a uniform random ``rain'' of points in the plane $(x,\tau)$: on average there is one point per unit area, and the numbers of points falling in non-overlapping regions are independent of each other (a so-called Poisson point process~\cite{Kingman}). The outcome of the measurement is then the position $x^*$ of the first point of the rain touched by the rising profile [Fig.~\ref{fig:rain}(b)]. As in the case of the fuses, the rain does not depend on the state, whereas the shape of the rising profile does. And the Born rule for the probability density follows from the same reasoning as before: the rising profile sweeps, above any interval $B$ of the box, an area which increases at the rate $\int_B|\psi(x)|^2\dd x$, so that the different intervals compete like fuses whose speeds are their Born probabilities
(Proposition~\ref{prop:rain} in the Appendix, see also~\cite{Sassoli2026EBR}).\footnote{The construction is not restricted to densities on an interval. More generally, for a given observable, let $\mathcal P_D$ denote its Born probability measure when the entity is in state $D$. If $m$ is a state-independent, sigma-finite reference measure with respect to which $\mathcal P_D$ is absolutely continuous for every state $D$, we can write $\mathcal P_D(\dd x)=\rho_D(x)m(\dd x)$, where $\rho_D$ is the corresponding Radon-Nikodym derivative. Starting from a Poisson rain with intensity $m(\dd x)\,\dd\tau$, the map $(x,\tau)\mapsto(x,\tau/\rho_D(x))$ on the region $\rho_D(x)>0$ produces a Poisson process with intensity $\mathcal P_D(\dd x)\,\dd u$. Its first point in the $u$ direction has location distributed according to $\mathcal P_D$ and time exponentially distributed with unit mean, independently of its location (see~\cite{Sassoli2026EBR,Maddison2016}). In a separable Hilbert space, one can choose $m$ to be the Born probability measure of a fixed faithful density operator. The construction thus also accommodates mixed and singular continuous spectra.}

\section{Concluding remarks}
\label{sec:conclusion}

We have presented a picture of a quantum measurement as a race of burning fuses, whose speeds are numerically equal to the Born probabilities and whose lengths are independent exponential random variables, describing the hidden measurement interactions. Despite its simplicity, the picture reproduces exactly the Born rule, for any number of outcomes, finite or infinite, and for continuous spectra. It makes particularly clear what, for a given measurement, depends on the state (the speeds, in a deterministic way, and the individual outcome and duration, jointly with the lengths) and what does not (the lengths and their statistical law, and the statistical law of the duration of the race). It shows that the exponential law is not an arbitrary choice: among independent and identically distributed lengths, for three or more outcomes it is the only one compatible with the Born rule, whereas measurements with two outcomes are exceptional, in analogy with Gleason's theorem. If the statistical law of the duration is required to be state-independent, exponential lengths are uniquely selected also for two outcomes. The race also accounts for the outcome statistics of degenerate measurements, through the grouping of fuses, and can be extended to measurements with infinitely many outcomes, where the geometrical description of the EBR becomes problematic if the representation is not properly renormalized~\cite{Sassoli2026EBR}.

Although the race has been presented here as a self-contained model, it is not an ad hoc construction: as shown in~\cite{Sassoli2026EBR}, it is equivalent to the outcome-selection mechanism of the EBR, in which the measurement interactions are represented by the points of an abstract simplex-shaped elastic membrane, and it is what this mechanism becomes when the number of outcomes tends to infinity.\footnote{\label{fn:EBR}To see the equivalence in the finite-dimensional case, normalize the lengths by their sum, defining $\lambda_j=\ell_j/\sum_k\ell_k$. For independent unit-mean exponential lengths, $(\lambda_1,\dots,\lambda_N)$ is uniformly distributed on the standard simplex, i.e., it has the Dirichlet distribution with all parameters equal to one. Since $\lambda_j/p_j=(\ell_j/p_j)/\sum_k\ell_k$, the index minimizing the ratios is unchanged by normalization. In the EBR, a point of barycentric coordinates $(\lambda_1,\dots,\lambda_N)$ lies in the region associated with outcome $a_i$ precisely when $\lambda_i/p_i$ is minimal (up to the boundaries of these regions, and with the usual convention for vanishing speeds). The two selection mechanisms are thus equivalent for each realization under this identification. The common factor $\sum_k\ell_k$ does not affect the outcome, but does affect the duration of the race.} The EBR, however, describes more than the race. The race only describes the indeterministic stage of the measurement, in which an outcome is selected. In the EBR, this stage is preceded by a deterministic one, which, for a non-degenerate measurement, consists in the point representing the initial state moving, inside the generalized Bloch ball, to the point representing the corresponding decohered state, i.e., the density operator obtained by removing, from the initial one, its off-diagonal elements in the eigenbasis of the measured observable. In that case, the selection of the outcome, and the transition to the corresponding eigenstate, then result from the collapse of the membrane, which the race of fuses describes in dynamical terms~\cite{AertsSassoli2014,Sassoli2026EBR}. In this sense, the EBR description is more complete, and possibly more fundamental, as it takes place directly in the space of states, and describes the whole transition from the initial state to the final one.

The race of exponential fuses is well known in other fields, and these connections may be useful in teaching. In chemistry, it is the mechanism of Gillespie's algorithm for the stochastic simulation of chemical reactions~\cite{Gillespie1977}: when several reactions compete, each with its own rate, the next one to occur is the one whose exponential ``fuse'' burns out first, and it is selected with a probability proportional to its rate. In nuclear physics, the same mathematics governs the branching ratios of a nucleus with several decay channels. In machine learning, maximizing the negatives of the logarithms of the burning times turns the race into the so-called Gumbel-max trick, a standard method for sampling from a discrete probability distribution~\cite{Maddison2014,Huijben2022}. And in mathematical psychology and econometrics, the race is equivalent to the random-utility models of choice, in which an agent chooses among several alternatives by maximizing a utility subject to random fluctuations~\cite{Luce1959,McFadden1974}. In this language, the Born rule, as produced by the race, is Luce's choice rule, with weights equal to the Born probabilities, and the theorem of Yellott mentioned in Section~\ref{sec:why} is the statement that, among such models, the one based on exponential fuses is the only one satisfying Luce's choice axiom for three or more alternatives~\cite{Yellott1977}. Given the role played by quantum probabilities in the modeling of human judgment and decision~\cite{Aerts2009,BusemeyerBruza2012}, this coincidence between a hidden-measurement model of quantum measurements and one of the oldest models of choice deserves to be explored further.

We conclude with one final observation. The hidden-measurement approach, or interpretation, does not, by itself, settle the question of the interpretation of quantum mechanics. What it shows is that the probabilistic structure of quantum measurements, often considered as the most mysterious aspect of the theory, can be understood in very simple terms: as the result of our lack of control over the way in which the entity and the measuring apparatus interact, combined with a deterministic bias exerted by the state on the outcome. A quantum measurement, in this view, is neither a pure discovery nor a pure creation process: it is a ``race,'' whose speeds are fixed by the state for a given measurement, but whose outcome is jointly determined, at each run, by the state and the hidden measurement interaction.

\appendix
\section{Mathematical results}
\label{app:proofs}

In this Appendix, we give the formal statements of the results used in the main text, with their proofs. Throughout, $E,E_1,E_2,\dots$ denote independent exponential random variables of unit mean, i.e., such that $P(E_j>x)=e^{-x}$, for $x\ge 0$, and $\langle\,\cdot\,\rangle$ denotes the expectation (the mean value). A statement is said to hold \emph{almost surely} if it holds with probability one.

\subsection{Memorylessness}

\begin{proposition}
\label{prop:memoryless}
Let $\ell$ be a positive and finite random variable, and let $G(x)=P(\ell>x)$. Then $G(s+x)=G(s)\,G(x)$, for all $s,x\ge 0$ [which according to (\ref{eq:memoryless}), for $G(s)>0$, is the statement that $P(\ell>s+x\,|\,\ell>s)=P(\ell>x)$] if and only if $G(x)=e^{-\kappa x}$, for some $\kappa>0$.
\end{proposition}

\begin{proof}
If $G(x)=e^{-\kappa x}$, then clearly $G(s+x)=G(s)\,G(x)$. Conversely, suppose that $G(s+x)=G(s)\,G(x)$, for all $s,x\ge 0$.
Note first that $G$ is non-increasing, as is any function of the form $P(\ell>x)$: if $x\le y$, then $\ell>y$ implies $\ell>x$, so that $G(y)\le G(x)$ (this also follows from the functional equation, since $G(s+x)=G(s)\,G(x)\le G(s)$, $G(x)$ being a probability, hence not larger than one).
Then, for all positive integers $m$ and $n$, $G(m/n)=G(1/n)^m$ and $G(1)=G(1/n)^n$, so that $G(m/n)=G(1)^{m/n}$. We have $G(1)>0$, since otherwise $G(1/n)$ would vanish for all $n$, and we would have $G(0)=\lim_{n\to\infty}G(1/n)=0$
[the events $\ell>1/n$ increase to the event $\ell>0$, so that, by the continuity of probability, their probabilities tend to $P(\ell>0)$],
whereas $G(0)=P(\ell>0)=1$. We also have $G(1)<1$. Indeed, if $G(1)=1$, then $G(m/n)=1$ for all positive integers $m$ and $n$, i.e., $G(r)=1$ for every positive rational number $r$. Given any real $x\ge 0$, we can choose a rational $r\ge x$, and since $G$ is non-increasing, $1\ge G(x)\ge G(r)=1$, so that $G(x)=1$ for all $x\ge 0$. This would mean that $P(\ell>x)=1$ for every $x$, so that $P(\ell=\infty)=\lim_{x\to\infty}P(\ell>x)=1$, in contradiction with the assumption that $\ell$ is finite. Writing $G(1)=e^{-\kappa}$, with $\kappa>0$, we thus have $G(x)=e^{-\kappa x}$ for all rational $x\ge 0$.
Finally, given any real $x>0$ and rational numbers $r$ and $r'$ such that $r\le x\le r'$, we have, $G$ being non-increasing, $e^{-\kappa r'}=G(r')\le G(x)\le G(r)=e^{-\kappa r}$, and letting $r$ and $r'$ tend to $x$, we obtain $G(x)=e^{-\kappa x}$ for all real $x\ge 0$.
\end{proof}

\subsection{The exponential race}

\begin{proposition}
\label{prop:race}
Let $\ell_1,\dots,\ell_N$ be independent exponential random variables of unit mean, let $p_1,\dots,p_N\ge 0$, with $\sum_{j=1}^N p_j=1$, and let $T_j=\ell_j/p_j$, with $T_j=+\infty$ if $p_j=0$. Then, almost surely, exactly one of the times $T_j$ is minimal. Denoting by $W$ its index (the winner of the race) and by $T^*=T_W$ the duration of the race, we have, for $i=1,\dots,N$ and $t\ge 0$,
\begin{equation}
P(W=i,\,T^*>t)=p_i\,e^{-t}
\label{eq:race-joint}
\end{equation}
In particular, $P(W=i)=p_i$ (the Born rule), $P(T^*>t)=e^{-t}$, and the winner and the duration of the race are independent.
\end{proposition}

\begin{proof}
Since the lengths are independent, so are the burning times $T_j$, and $P(T_j>t)=P(\ell_j>p_jt)=e^{-p_jt}$. For $p_j=0$, this gives $P(T_j>t)=1$ for all $t$, in agreement with $T_j=+\infty$: a fuse of zero speed never burns out. For $p_j>0$, $T_j$ has probability density $f_j(t)=p_je^{-p_jt}$, for $t>0$. For each $i$, consider the event $A_i$ that the $i$-th fuse burns out strictly before all the others, i.e., $T_i<T_j$ for all $j\neq i$. These events are disjoint. If $p_i=0$, $A_i$ cannot occur, since the $i$-th fuse never burns out. If $p_i>0$, the event that $A_i$ occurs and $T_i>t$ is the event that the $i$-th fuse burns out at some time $u>t$, while all the other fuses are still burning at that time. The density of $T_i$ at $u$ is $p_ie^{-p_iu}$, and, by independence, the probability that all the other fuses are still burning at time $u$ is $\prod_{j\neq i}e^{-p_ju}=e^{-(1-p_i)u}$. Integrating the product of this density and survival probability over all $u>t$, we obtain
\begin{equation}
P(A_i,\,T_i>t)=\int_t^\infty p_ie^{-p_iu}\,e^{-(1-p_i)u}\,\dd u=p_i\int_t^\infty e^{-u}\,\dd u=p_ie^{-t}
\end{equation}
an equality which also holds, trivially, when $p_i=0$. For $t=0$, it gives $P(A_i)=p_i$, so that $P(A_1)+\dots+P(A_N)=1$. Hence, almost surely, one of the disjoint events $A_i$ occurs, i.e., exactly one fuse burns out before all the others: ties have probability zero, and the winner $W$ is almost surely well defined, with $W=i$ when $A_i$ occurs, and $T^*=T_W$. Equation~(\ref{eq:race-joint}) is then the above equality, $P(W=i)=p_i$ is the Born rule, and summing~(\ref{eq:race-joint}) over $i$ gives $P(T^*>t)=e^{-t}$. Hence, $P(W=i,\,T^*>t)=P(W=i)\,P(T^*>t)$, which is the independence of $W$ and $T^*$.
\end{proof}

\subsection{Non-exponential fuses}
\label{app:examples}

\paragraph{Gamma lengths.} If $\ell_1$ and $\ell_2$ are independent, with the gamma density~(\ref{eq:gamma}), the share $s=\ell_1/(\ell_1+\ell_2)$ has the beta density $x^{k-1}(1-x)^{k-1}/B(k,k)$, $0<x<1$, with $B(k,k)=\Gamma(k)^2/\Gamma(2k)$~\cite{Devroye}. By~(\ref{eq:share}), the probability of the outcome $a_1$ is therefore the regularized incomplete beta function
\begin{equation}
P(a_1)=\frac{1}{B(k,k)}\int_0^{p_1}x^{k-1}(1-x)^{k-1}\,\dd x
\label{eq:Pgamma}
\end{equation}
which is plotted in Fig.~\ref{fig:otherlaws}(a). For $k=1$, the integrand is equal to one, $B(1,1)=1$, and $P(a_1)=p_1$. For $k\to\infty$, the beta density concentrates around $x=\frac{1}{2}$, and $P(a_1)$ tends to $0$ for $p_1<\frac{1}{2}$ and to $1$ for $p_1>\frac{1}{2}$. For $k\to 0$, it concentrates, with equal weights, around $x=0$ and $x=1$, and $P(a_1)$ tends to $\frac{1}{2}$, for $0<p_1<1$.

\paragraph{Lengths $\bf{1/E}$.} Assuming first that all the speeds are strictly positive, if $\ell_j=1/E_j$, then $T_j=1/(p_jE_j)$, and the first fuse wins if $T_1<T_j$, i.e., if $E_j<(p_1/p_j)\,E_1$, for all $j\neq 1$. For $N=3$, condition on $E_1=x$ in the sense of conditional densities. The first fuse then wins if $E_2<p_1x/p_2$ and $E_3<p_1x/p_3$. Since $E_2$ and $E_3$ are independent of $E_1$ and of each other, and $P(E_j<y)=1-e^{-y}$, these two conditions are satisfied with probabilities $1-e^{-p_1x/p_2}$ and $1-e^{-p_1x/p_3}$, respectively. Integrating the product of these conditional probabilities against the density $e^{-x}$ of $E_1$, we obtain
\begin{equation}
P(a_1)=\int_0^\infty e^{-x}\Big(1-e^{-p_1x/p_2}\Big)\Big(1-e^{-p_1x/p_3}\Big)\,\dd x
\end{equation}
Expanding the product, and using $\int_0^\infty e^{-cx}\dd x=1/c$, for $c>0$, the four resulting terms give
\begin{equation}
P(a_1)=1-\frac{p_2}{p_1+p_2}-\frac{p_3}{p_1+p_3}+\frac{1}{1+p_1/p_2+p_1/p_3}
\end{equation}
which for $p_2=p_3=(1-p_1)/2$ is plotted in Fig.~\ref{fig:otherlaws}(b). For instance, for the Born probabilities $(\frac{1}{2},\frac{1}{4},\frac{1}{4})$, we obtain $P(a_1)=\frac{8}{15}\neq\frac{1}{2}$. For $N=2$, the same calculation gives $P(a_1)=1-p_2/(p_1+p_2)=p_1$, in agreement with Theorem~\ref{thm:unique}(a). The cases of vanishing speeds are obtained by omitting the inactive fuses.

\subsection{Uniqueness of exponential fuses}

\begin{theorem}
\label{thm:unique}
Let $Y_1,\dots,Y_N$, $N\ge 2$, be independent and identically distributed positive and finite random variables, describing the lengths of the fuses. We say that the race reproduces the Born rule if, for every $p=(p_1,\dots,p_N)$ with $p_j>0$ and $\sum_jp_j=1$, and for every $i$,
\begin{equation}
P\big(Y_i/p_i<Y_j/p_j,\ \text{for all } j\neq i\big)=p_i
\label{eq:Born-Y}
\end{equation}
\begin{itemize}
\item[(a)] For $N=2$, the race reproduces the Born rule if and only if $Y_2/Y_1$ has the same law as $E_2/E_1$. This is the case if the $Y_j$ are exponential, but also if $Y_j=1/E_j$, and for infinitely many other laws.
\item[(b)] For $N\ge 3$, the race reproduces the Born rule if and only if the $Y_j$ have the same law as $cE$, for some $c>0$, i.e., if and only if the fuses are exponential, up to the choice of the unit of length.
\end{itemize}
\end{theorem}

\begin{proof}
\emph{Step 1: the law of the ratios.} Suppose that the race reproduces the Born rule. The $N$ events in~(\ref{eq:Born-Y}) are disjoint, and their probabilities add up to one, so that ties for the minimum have zero probability. Consider the event that the $N$-th fuse wins, and let $\varrho_j=Y_j/Y_N$ and $a_j=p_j/p_N$, for $j<N$. With this notation, this event, $Y_N/p_N<Y_j/p_j$, for all $j<N$, reads $\varrho_j>a_j$, for all $j<N$, and since $p_N(1+a_1+\dots+a_{N-1})=1$, (\ref{eq:Born-Y}) gives
\begin{equation}
P(\varrho_1>a_1,\dots,\varrho_{N-1}>a_{N-1})=\frac{1}{1+a_1+\dots+a_{N-1}}
\label{eq:ratios}
\end{equation}
for all $a_1,\dots,a_{N-1}>0$, since every choice of these positive numbers corresponds to a state, with $p_N=(1+a_1+\dots+a_{N-1})^{-1}$ and $p_j=a_jp_N$. By Proposition~\ref{prop:race}, the same equality holds for exponential fuses. The sets $\{\varrho_j>a_j,\ \text{for all } j<N\}$ are closed under intersection and generate all the events concerning $(\varrho_1,\dots,\varrho_{N-1})$, and two probability laws which agree on such a family agree everywhere~\cite{Billingsley}. Hence, the ratios $(Y_1/Y_N,\dots,Y_{N-1}/Y_N)$ have the same joint law as $(E_1/E_N,\dots,E_{N-1}/E_N)$. Conversely, if this is the case, the race reproduces the Born rule, since the winner only depends on these ratios, and the exponential race does. For $N=2$, this proves the first statement of (a).

\emph{Step 2: two outcomes.} Let $M(s)=\langle Y_1^s\rangle$, for real $s$. Since $Y_1^s=e^{s\ln Y_1}$, $M$ is the moment generating function of $\ln Y_1$, and if it is finite on an open interval containing $0$, it determines the law of $\ln Y_1$, hence that of $Y_1$~\cite{Billingsley}. For exponential variables, $\langle E^s\rangle=\int_0^\infty x^se^{-x}\dd x=\Gamma(1+s)$, for $s>-1$. For $N=2$, by independence, $\langle(Y_2/Y_1)^s\rangle=M(s)M(-s)$ (with the product understood in the extended positive reals), and the condition of (a) is equivalent to
\begin{equation}
M(s)\,M(-s)=\Gamma(1+s)\,\Gamma(1-s),\quad |s|<1
\label{eq:Mellin2}
\end{equation}
In particular, both factors in~(\ref{eq:Mellin2}) are finite on $(-1,1)$, since neither is zero. For $Y_j=1/E_j$, the ratio $Y_2/Y_1=E_1/E_2$ has the same law as $E_2/E_1$, by symmetry, whereas $1/E$ is not exponential (its mean is infinite). Infinitely many other solutions are described in the remark below.

\emph{Step 3: three or more outcomes.} For $N\ge 3$, by Step 1, the pair $(Y_1/Y_N,Y_2/Y_N)$, formed by two of the ratios, has the same joint law as $(E_1/E_N,E_2/E_N)$. Computing $\langle(Y_1/Y_N)^a(Y_2/Y_N)^b\rangle$ in both cases, by independence, we obtain
\begin{equation}
M(a)\,M(b)\,M(-a-b)=\Gamma(1+a)\,\Gamma(1+b)\,\Gamma(1-a-b)
\label{eq:Mellin3}
\end{equation}
for all real $a,b$ satisfying $|a|,|b|,|a+b|<1$, where the right-hand side is finite. For $b=0$, (\ref{eq:Mellin3}) reduces to~(\ref{eq:Mellin2}), so that $M$ is finite on the interval $(-1,1)$, where it is analytic, and so is the function $\varphi(s)=\ln M(s)-\ln\Gamma(1+s)$, which satisfies $\varphi(0)=0$. Taking the logarithm of~(\ref{eq:Mellin3}), we obtain $\varphi(a)+\varphi(b)+\varphi(-a-b)=0$, which for $b=0$ gives $\varphi(-a)=-\varphi(a)$, so that
\begin{equation}
\varphi(a+b)=\varphi(a)+\varphi(b),\quad |a|,|b|,|a+b|<1
\end{equation}
Differentiating with respect to $b$ and setting $b=0$, we find $\varphi'(a)=\varphi'(0)$, so that $\varphi(s)=s\ln c$, with $c=e^{\varphi'(0)}>0$. Hence, $M(s)=c^s\,\Gamma(1+s)=\langle(cE)^s\rangle$, for $|s|<1$, and $Y_1$ has the same law as $cE$, and so do all the $Y_j$, which are identically distributed. Conversely, if the $Y_j$ have the law of $cE$, the factor $c$ cancels out in the ratios, and the race reproduces the Born rule, by Proposition~\ref{prop:race}.
\end{proof}

\begin{remark}
By~(\ref{eq:Mellin2}), fuses whose function $M$ is finite on $(-1,1)$ reproduce the Born rule for two outcomes if and only if $\varphi(s)=\ln M(s)-\ln\Gamma(1+s)$ is an odd function. Not every odd function is admissible, however, since $M(s)=e^{\varphi(s)}\,\Gamma(1+s)$ must be of the form $\langle Y^s\rangle$, for some positive random variable $Y$, which is a global constraint. For instance, $\ln M$ must be convex, being the cumulant generating function of $\ln Y$, which excludes $\varphi(s)=\lambda s^3$ for $\lambda>\pi^2/6$, since the second derivative of $\ln M$ at $s=-\frac{1}{2}$ is then $\pi^2/2-3\lambda<0$. Infinitely many admissible odd functions are given by $\varphi_b(s)=\ln\Gamma(1+b-s)-\ln\Gamma(1+b+s)$, with $b>0$. Indeed, let $B$ and $G$ be independent, with $B$ having the density $b(1-x)^{b-1}$ on $(0,1)$ and $G$ the gamma density~(\ref{eq:gamma}) with shape parameter $k=1+b$. Then $\langle B^s\rangle=\Gamma(1+s)\Gamma(1+b)/\Gamma(1+b+s)$, for $s>-1$, and $\langle G^{-s}\rangle=\Gamma(1+b-s)/\Gamma(1+b)$, for $s<1+b$, so that the fuses $Y=B/G$ have
\begin{equation}
M(s)=\langle B^s\rangle\langle G^{-s}\rangle=\frac{\Gamma(1+s)\,\Gamma(1+b-s)}{\Gamma(1+b+s)}=e^{\varphi_b(s)}\,\Gamma(1+s),\quad -1<s<1+b
\end{equation}
For $b=1$, $B$ is uniform on $(0,1)$ and $G$ has the law of $E_1+E_2$. These laws are all different, even up to a change of the unit of length, since the interval $(-1,1+b)$ on which $M$ is finite depends on $b$ and is unchanged by a rescaling of $Y$. They are also different from the exponential law ($\varphi=0$, $M$ finite for $s>-1$) and from the law of $1/E$ ($M$ finite for $s<1$), between which they interpolate: $Y$ tends in distribution to $1/E$ for $b\to0^+$, and $b^2Y$ tends in distribution to $E$ for $b\to\infty$. Indeed, as $b\to0^+$, $B$ converges in probability to $1$, whereas $G$ converges in distribution to $E$. As $b\to\infty$, $bB$ converges in distribution to $E$, since $P(bB>x)=(1-x/b)^b\to e^{-x}$, for fixed $x\ge0$ and $b>x$, whereas $G/b$ converges in probability to $1$ (its mean tends to $1$ and its variance to $0$). The two stated limits then follow from the continuous mapping theorem and Slutsky's theorem.
\end{remark}

\begin{remark}
In the language of the random-utility models, with $\xi_j=-\ln Y_j$, the winner of the race maximizes $\ln p_j+\xi_j$, and Theorem~\ref{thm:unique}(b) is a version of a theorem of Yellott~\cite{Yellott1977}, according to which, among such models with independent and identically distributed fluctuations, the Gumbel distribution, which is the law of $-\ln E$, is the only one (up to a shift) satisfying Luce's choice axiom for three or more alternatives. The dichotomy between two outcomes and three or more outcomes parallels the one of Gleason's theorem, as analyzed in~\cite{SassoliGleason}: there, for $N\ge 3$, the normalization of the probabilities leads to a Cauchy functional equation, which forces the Born rule, whereas for $N=2$ it only requires a certain function to be odd, as does~(\ref{eq:Mellin2}) here, which can be written $\varphi(s)+\varphi(-s)=0$
(with the difference that here not every odd function corresponds to a law of the lengths, see the above Remark).
\end{remark}

\subsection{State-independent duration}

\begin{proposition}
\label{prop:duration}
Let $Y_1,\dots,Y_N$, $N\ge2$, be independent and identically distributed positive and finite random variables. For normalized speeds $p_j\ge0$, $\sum_jp_j=1$, define $T^*(p)=\min_jY_j/p_j$, with $Y_j/0=+\infty$. The law of $T^*(p)$ is independent of $p$ if and only if the lengths are exponentially distributed, up to a common scale factor.
\end{proposition}

\begin{proof}
Let $G(x)=P(Y_j>x)$. For $t\ge0$, by independence, $P(T^*(p)>t)=\prod_jG(p_jt)$. Taking $p=(1,0,\dots,0)$ gives $G(t)$, whereas taking $p=(a,1-a,0,\dots,0)$ gives $G(at)G[(1-a)t]$, for $0\le a\le1$. Hence state-independence implies $G(x)G(y)=G(x+y)$ for all $x,y\ge0$, by taking $t=x+y$ and $a=x/(x+y)$ when $t>0$. By Proposition~\ref{prop:memoryless}, $G(x)=e^{-\kappa x}$ for some $\kappa>0$. Conversely, for this law, $\prod_jG(p_jt)=e^{-\kappa t}$, independently of $p$. In particular, it is sufficient to require that the law of the duration be the same for the vectors $(a,1-a,0,\dots,0)$ as for $(1,0,\dots,0)$, for all $a\in[0,1]$.
\end{proof}

\subsection{Degenerate measurements}

\begin{proposition}
\label{prop:grouping}
In the setting of Proposition~\ref{prop:race}, let $I_1,\dots,I_M$ be a partition of $\{1,\dots,N\}$ into disjoint blocks, with $P_k=\sum_{j\in I_k}p_j>0$, let $T'_k=\min_{j\in I_k}T_j$ be the time at which the first fuse of the $k$-th block burns out, and $W_k$ the index of that fuse.
\begin{itemize}
\item[(i)] The times $T'_1,\dots,T'_M$ are independent, and $P(T'_k>t)=e^{-P_kt}$: the blocks behave as exponential fuses, with speeds $P_k$.
\item[(ii)] For each $k$, $W_k$ is independent of $T'_k$, with $P(W_k=j)=p_j/P_k$, for $j\in I_k$, and the pairs $(W_k,T'_k)$, $k=1,\dots,M$, are independent of each other.
\item[(iii)] Let $K$ be the index of the block containing the winner $W$ of the race, i.e., $W\in I_K$. Then $P(K=k)=P_k$ and, for $j\in I_k$, $P(W=j\,|\,K=k)=p_j/P_k$.
\end{itemize}
\end{proposition}

\begin{proof}
(i) The blocks involve disjoint sets of independent fuses, and $P(T'_k>t)=\prod_{j\in I_k}e^{-p_jt}=e^{-P_kt}$. (ii) The fuses of the $k$-th block, with the speeds $p_j/P_k$, which add up to one, form an exponential race, whose burning times are $P_kT_j$, $j\in I_k$, whose winner is $W_k$ and whose duration is $P_kT'_k$. By Proposition~\ref{prop:race}, $P(W_k=j,\,P_kT'_k>t)=(p_j/P_k)\,e^{-t}$, which proves the first statement, and the second follows from the independence of the fuses of different blocks. (iii) The index $K$ minimizes the times $T'_k$, so that, by (i) and Proposition~\ref{prop:race}, $P(K=k)=P_k$. Moreover, $K$ only depends on $(T'_1,\dots,T'_M)$, which by (ii) is independent of $(W_1,\dots,W_M)$, and $W=W_K$. Hence, for $j\in I_k$, $P(W=j,\,K=k)=P(K=k)\,P(W_k=j)=p_j$, and $P(W=j\,|\,K=k)=p_j/P_k$.
\end{proof}

\begin{remark}
If $D$ is the state of the entity, and $\Pi_k=\sum_{j\in I_k}P_j$ the projection onto the eigenspace associated with the $k$-th block, the probability $p_j/P_k$ is the Born probability of the outcome $a_j$ in the state $\Pi_kD\Pi_k/P_k$, i.e., in the post-measurement state given by the L\"uders rule. Point (iii) thus shows that the joint statistics of the block and the fine outcome agree with those of a degenerate L\"uders measurement followed by a projective measurement refining the selected block into the projections $P_j$, $j\in I_k$. This does not determine the state transformation of the degenerate measurement itself.
\end{remark}

\begin{remark}
The distinction between statistical equivalence and equivalence for each realization can be illustrated by three fuses of unit length. Group the first two fuses into a block. For the speeds $(0.55,0.05,0.40)$, the block burns out at time $1/0.55\approx1.82$, before the third fuse, which burns out at time $2.5$. For the speeds $(0.30,0.30,0.40)$, the block burns out at time $1/0.30\approx3.33$, after the third fuse. In both cases, the total speed of the block is $0.60$, the speed of the third fuse is $0.40$, and the original lengths are the same. Thus, any rule constructing the effective lengths using only the original lengths and the block speeds would give the same coarse race in both cases and could not reproduce both individual coarse outcomes. The example persists under sufficiently small perturbations of the original lengths, so the discrepancy is not restricted to a set of zero probability for exponential lengths.
\end{remark}

\begin{remark}
The additivity of the speeds in (i) is specific to exponential fuses. For instance, for the so-called Weibull fuses, with $P(Y>x)=e^{-x^q}$, $q>0$, the probability that neither of two fuses of speeds $p_1$ and $p_2$ has burned out at time $t$ is $e^{-(p_1^q+p_2^q)\,t^q}$. The bundle is again a Weibull fuse, but its speed $(p_1^q+p_2^q)^{1/q}$ depends on how the total speed $p_1+p_2$ is shared between the two fuses, unless $q=1$.
\end{remark}

\subsection{Fuse recycling}

\begin{proposition}
\label{prop:update}
In the setting of Proposition~\ref{prop:race}, let $W=i$ be the winner of the race and $T^*$ its duration, and let $\ell'_i=T^*$ and $\ell'_j=\ell_j-p_jT^*$, for $j\neq i$. Then, conditionally on $W=i$, for every $i$ with $p_i>0$, the lengths $\ell'_1,\dots,\ell'_N$ are independent exponential random variables of unit mean. In particular, they are independent of the outcome. Moreover, $\sum_j\ell'_j=\sum_j\ell_j$.
\end{proposition}

\begin{proof}
Fix $i$ with $p_i>0$. On the event $W=i$, use the variables $t=T^*$ and $r_j=\ell_j-p_jt$, for $j\neq i$. Up to null sets, the inverse change of variables is $\ell_i=p_it$, $\ell_j=r_j+p_jt$, with $t>0$ and $r_j>0$. The absolute value of its Jacobian determinant is $p_i$. The original joint density is $\exp(-\sum_j\ell_j)$, and $\sum_j\ell_j=t+\sum_{j\neq i}r_j$, since $\sum_jp_j=1$. Hence the joint density of $(t,(r_j)_{j\neq i})$ on the event $W=i$ is
\begin{equation}
p_ie^{-t}\prod_{j\neq i}e^{-r_j}
\end{equation}
Dividing by $P(W=i)=p_i$ gives the conditional joint density $e^{-t}\prod_{j\neq i}e^{-r_j}$. Thus $T^*$ and the residual lengths $\ell_j-p_jT^*$ are, conditionally on $W=i$, independent unit-mean exponential variables. This conditional law is the same for every possible winner. Finally, since $\ell_i=p_iT^*$, we have $\sum_j\ell'_j=T^*+\sum_{j\neq i}\ell_j-(1-p_i)T^*=\sum_j\ell_j$. Note also that, for a given vector of speeds, the update is invertible if the outcome is known: $\ell_i=p_i\ell'_i$ and $\ell_j=\ell'_j+p_j\ell'_i$, for $j\neq i$.
\end{proof}

\begin{remark}
For $N=2$, with $p_1,p_2>0$, let $x=\ell_1/(\ell_1+\ell_2)$, which is uniformly distributed (Section~\ref{sec:fluctuate}). The outcome is $a_1$ if $x<p_1$, and $a_2$ otherwise. Since the total length is conserved, the updated share $x'=\ell'_1/(\ell'_1+\ell'_2)$ is $x'=x/p_1$ if the outcome is $a_1$, and $x'=(x-p_1)/p_2$ if it is $a_2$. These are precisely the two update rules of Schr\"odinger's model~\cite{DelSanto2026}, in which a photon carrying the hidden number $x$ is transmitted by a polarizer if $x\ge p_1$, $p_2$ being the transmission probability given by Malus' law: the second rule applies to the transmitted photons, the first one to the reflected ones.
\end{remark}

\subsection{Countably many outcomes}

\begin{proposition}
\label{prop:infinite}
Let $\ell_1,\ell_2,\dots$ be independent exponential random variables of unit mean, let $q_1,q_2,\dots\ge 0$, not all zero, and let $T_j=\ell_j/q_j$, with $T_j=+\infty$ if $q_j=0$.
\begin{itemize}
\item[(a)] If $S=\sum_jq_j<\infty$, then, almost surely, exactly one of the $T_j$ is minimal, and its index $W$ satisfies $P(W=i,\,T^*>t)=(q_i/S)\,e^{-St}$. In particular, for $q_j=p_j$, with $\sum_jp_j=1$, we have $P(W=i)=p_i$ and $P(T^*>t)=e^{-t}$.
\item[(b)] If $\sum_jq_j=\infty$, then, almost surely, $\inf_jT_j=0$, whereas $T_j>0$ for all $j$: no fuse burns out first, and the race has no winner.
\end{itemize}
\end{proposition}

\begin{proof}
(a) For each $i$, consider the event $A_i$ that the $i$-th fuse burns out strictly before all the others, i.e., $T_i<T_j$ for all $j\neq i$. These events are disjoint, and $A_i$ cannot occur if $q_i=0$. If $q_i>0$, as in the proof of Proposition~\ref{prop:race}, the event that $A_i$ occurs and $T_i>t$ is the event that the $i$-th fuse burns out at some time $u>t$, while all the other fuses are still burning at that time. The events that the first $n$ fuses other than the $i$-th one are still burning at time $u$ decrease, as $n$ increases, to the event that all of them are, so that, by the continuity of probability, the latter has probability $\lim_{n\to\infty}\prod_{j\le n,\,j\neq i}e^{-q_ju}=e^{-(S-q_i)u}$. Hence,
\begin{equation}
P(A_i,\,T_i>t)=\int_t^\infty q_ie^{-q_iu}\,e^{-(S-q_i)u}\,\dd u=\frac{q_i}{S}\,e^{-St}
\end{equation}
an equality which also holds, trivially, when $q_i=0$. For $t=0$, it gives $P(A_i)=q_i/S$, so that $\sum_iP(A_i)=1$. Hence, almost surely, one of the disjoint events $A_i$ occurs, i.e., exactly one fuse burns out before all the others, although there are infinitely many of them. The winner $W$ is thus almost surely well defined, with $W=i$ when $A_i$ occurs, and $T^*=T_W$, and the above equality is the statement of (a). (b) For every $t>0$ and every $n$, $P(\inf_jT_j>t)\le P(\min_{j\le n}T_j>t)=e^{-t\sum_{j\le n}q_j}$, which tends to zero as $n\to\infty$. Hence, $\inf_jT_j=0$ almost surely. On the other hand, each $\ell_j$ is almost surely positive, and since there are countably many of them, almost surely all the $T_j$ are positive, so that the infimum is not attained.
\end{proof}

\begin{remark}
Since multiplying all the speeds by the same factor does not change the winner, case (a) with $S\neq 1$ describes the same measurement as the speeds $q_j/S$, which add up to one. Thus, for a nonzero sequence of speeds, the race produces an outcome exactly when the speeds can be normalized into a probability distribution for the given measurement.
\end{remark}

\subsection{A continuum of outcomes}

\begin{proposition}
\label{prop:rain}
Consider a Poisson point process of unit intensity in the half-strip $[0,L]\times(0,\infty)$ of the plane $(x,\tau)$, i.e., a random set of points such that the number of points in a region of area $A$ is a Poisson random variable of mean $A$, the numbers of points in disjoint regions being independent~\cite{Kingman}. We call this random set of points the rain. Let $\rho(x)=|\psi(x)|^2$ be a finite-valued probability density on $[0,L]$. 
\begin{itemize}
\item[(a)] Divide $[0,L]$ into $N$ cells of width $\epsilon=L/N$, let $H_j$ be the height of the lowest point of the rain above the $j$-th cell, and let $\ell_j=\epsilon H_j$. Then $\ell_1,\dots,\ell_N$ are independent exponential random variables of unit mean.
\item[(b)] Almost surely, exactly one point $(x^*,\tau^*)$ of the rain minimizes the ratio $\tau/\rho(x)$ (with $\tau/0=+\infty$). The number $U^*=\tau^*/\rho(x^*)$ satisfies $P(U^*>u)=e^{-u}$ and, for every interval $B\subset[0,L]$, $P(x^*\in B)=\int_B\rho(x)\,\dd x$, independently of $U^*$.
\end{itemize}
\end{proposition}

\begin{proof}
Since a probability density is only defined up to a set of zero length, the assumption that $\rho$ is finite-valued is no restriction. Indeed, changing $\rho$ on such a set changes none of its integrals, and almost surely does not affect the race, since the region of the half-strip above a set of zero length has zero area, and therefore almost surely contains no point of the rain.

(a) We have $\ell_j>x$ if and only if there is no point of the rain in the rectangle whose base is the $j$-th cell and whose height is $x/\epsilon$. Its area being $x$, this has probability $e^{-x}$, and since the rectangles associated with different cells are disjoint, the $\ell_j$ are independent. 

(b) For $u>0$, the region $R_u=\{(x,\tau):\tau\le u\,\rho(x)\}$ under the profile $u\,\rho(x)$ has area $u\int_0^L\rho(x)\,\dd x=u$. The number of points of the rain it contains is therefore a Poisson random variable of mean $u$, which is almost surely finite, and the probability that it contains no point is $e^{-u}$, which tends to zero as $u\to\infty$. Hence, almost surely, there is a $u$ for which $R_u$ contains at least one point, and since it contains finitely many, the minimum $U^*$ of $\tau/\rho(x)$ over the points of the rain is attained among them. Moreover, $U^*>u$ if and only if $R_u$ contains no point, so that $P(U^*>u)=e^{-u}$. Now, let $B_1,\dots,B_M$ be disjoint intervals covering $[0,L]$, and let $U_k$ be the minimum of $\tau/\rho(x)$ over the points of the rain above $B_k$, taking $U_k=+\infty$ if $P(B_k)=0$. The parts of the rain above the different $B_k$ are independent Poisson processes, and $U_k>u$ if and only if there is no point in the part of $R_u$ above $B_k$, whose area is $u\,P(B_k)$, with $P(B_k)=\int_{B_k}\rho(x)\,\dd x$, so that $P(U_k>u)=e^{-u\,P(B_k)}$. The $U_k$ are thus the burning times of independent exponential fuses, with speeds $P(B_k)$ adding up to one, and $U^*=\min_kU_k$. By Proposition~\ref{prop:race}, almost surely only one of the $U_k$ is equal to $U^*$, and it is $U_k$ with probability $P(B_k)$, independently of $U^*$.

It follows that the minimum $U^*$ is almost surely attained at a single point of the rain. Indeed, two distinct points with the same ratio $\tau/\rho(x)$ have different abscissas, since two points with the same abscissa and the same ratio also have the same height. If two distinct points realized the minimum, they would thus belong, for $m$ large enough, to different intervals of the partition of $[0,L]$ into $2^m$ intervals of equal length, and two of the corresponding $U_k$ would be equal to $U^*$. For each $m$ this has probability zero, and since there are countably many values of $m$, the probability that it happens for some $m$ is also zero. Finally, given an interval $B$, consider a partition of $[0,L]$ in which $B$ is one of the intervals. The point $x^*$ lies in $B$ if and only if the fuse associated with $B$ wins, which has probability $\int_B\rho(x)\,\dd x$, independently of $U^*$.
\end{proof}

\begin{remark} 
By (a), for every $N$, the cells compete as the exponential fuses of Section~\ref{sec:Born}, with speeds $p_j=\int_{\text{cell } j}\rho(x)\,\dd x$, the $j$-th fuse burning out at the time $\ell_j/p_j=H_j/(p_j/\epsilon)$ at which the staircase profile of Fig.~\ref{fig:rain}(a) reaches the lowest point above the $j$-th cell. When $\rho$ is continuous and the finite races are constructed from the same rain, almost surely the winning cell contains the point $x^*$ selected by the continuum race for all sufficiently large $N$~\cite{Sassoli2026EBR}. Indeed, the staircase densities $\rho_N$ (the cell averages of $\rho$) converge uniformly to $\rho$. For the unique winning point $(x^*,\tau^*)$ of the continuous race, $\rho(x^*)>0$ and $\tau^*/\rho_N(x^*)\to U^*$. Let $C=\|\rho\|_\infty$ and choose $u>U^*$. Eventually every winning point for the staircase race must have height at most $uC$, because $\rho_N\le C$ and the point $(x^*,\tau^*)$ has staircase time less than $u$. There are almost surely only finitely many points below this height (this holds simultaneously for every finite height). Among these points, the ratio for each point with $\rho(x)>0$ converges to its continuum ratio, while for points with $\rho(x)=0$ it tends to $+\infty$. By uniqueness of the continuum minimizer, the same point wins for all sufficiently large $N$. The winning cell therefore contains $x^*$, which justifies the description given in Section~\ref{sec:infinite}. Note that the partitions need not be nested; uniform partitions for all positive integers $N$ suffice. The argument also shows that the durations of the finite races converge almost surely to the duration of the continuum race, since eventually they are given by $\tau^*/\rho_N(x^*)$, which converges to $U^*$.
\end{remark}

\section*{Declaration of generative AI use}
 The article was developed by the author drawing also on a dialogue with the artificial intelligence assistant Claude (Anthropic). ChatGPT (OpenAI) was subsequently used for critical review and assistance in revising the exposition and mathematical arguments. The author takes full responsibility for the content of the publication.


\begin{thebibliography}{99}

\bibitem{Sassoli2013}
M. Sassoli de Bianchi, ``Quantum dice,'' Ann. Phys. \textbf{336}, 56--75 (2013).

\bibitem{Aerts1986}
D. Aerts, ``A possible explanation for the probabilities of quantum mechanics,'' J. Math. Phys. \textbf{27}, 202--210 (1986).

\bibitem{AertsSassoli2014}
D. Aerts and M. Sassoli de Bianchi, ``The extended Bloch representation of quantum mechanics and the hidden-measurement solution to the measurement problem,'' Ann. Phys. \textbf{351}, 975--1025 (2014); Erratum: Ann. Phys. \textbf{366}, 197--198 (2016).

\bibitem{AertsSassoli2016}
D. Aerts and M. Sassoli de Bianchi, ``The extended Bloch representation of quantum mechanics: Explaining superposition, interference, and entanglement,'' J. Math. Phys. \textbf{57}, 122110 (2016).

\bibitem{AertsSassoli2017}
D. Aerts and M. Sassoli de Bianchi, ``Do spins have directions?,'' Soft Comput. \textbf{21}, 1483--1504 (2017).

\bibitem{AertsSassoli2019}
D. Aerts and M. Sassoli de Bianchi, ``The extended Bloch representation of quantum mechanics for infinite-dimensional entities,'' in: \emph{Probing the Meaning of Quantum Mechanics. Information, Contextuality, Relationalism and Entanglement}, D. Aerts, M. L. Dalla Chiara, C. de Ronde and D. Krause (eds.), World Scientific, pp. 11--25 (2019).

\bibitem{Sassoli2026EBR}
M. Sassoli de Bianchi, ``The infinite-dimensional extended Bloch representation,'' arXiv:2611.32498 [quant-ph].

\bibitem{Gillespie1977}
D. T. Gillespie, ``Exact stochastic simulation of coupled chemical reactions,'' J. Phys. Chem. \textbf{81}, 2340--2361 (1977).

\bibitem{Maddison2014}
C. J. Maddison, D. Tarlow and T. Minka, ``A$^*$ Sampling,'' Advances in Neural Information Processing Systems \textbf{27} (2014); arXiv:1411.0030.

\bibitem{Maddison2016}
C. J. Maddison, ``A Poisson process model for Monte Carlo,'' in: \emph{Perturbations, Optimization, and Statistics}, MIT Press, Cambridge, MA, pp. 193--232 (2016); arXiv:1602.05986.

\bibitem{Huijben2022}
I. A. M. Huijben, W. Kool, M. B. Paulus and R. J. G. van Sloun, ``A review of the Gumbel-max trick and its extensions for discrete stochasticity in machine learning,'' IEEE Trans. Pattern Anal. Mach. Intell. \textbf{45}, 1353--1371 (2023); arXiv:2110.01515.

\bibitem{Luce1959}
R. D. Luce, \emph{Individual Choice Behavior: A Theoretical Analysis}, Wiley, New York (1959).

\bibitem{McFadden1974}
D. McFadden, ``Conditional logit analysis of qualitative choice behavior,'' in: P. Zarembka (ed.), \emph{Frontiers in Econometrics}, Academic Press, New York, pp. 105--142 (1974).

\bibitem{Yellott1977}
J. I. Yellott, ``The relationship between Luce's Choice Axiom, Thurstone's Theory of Comparative Judgment, and the double exponential distribution,'' J. Math. Psychol. \textbf{15}, 109--144 (1977).

\bibitem{Pearle1976}
P. Pearle, ``Reduction of the state vector by a nonlinear Schr\"odinger equation,'' Phys. Rev. D \textbf{13}, 857--868 (1976).

\bibitem{BassiGhirardi2003}
A. Bassi and G. C. Ghirardi, ``Dynamical reduction models,'' Phys. Rep. \textbf{379}, 257--426 (2003).

\bibitem{Mertens2023}
L. Mertens, M. Wesseling and J. van Wezel, ``An objective collapse model without state dependent stochasticity,'' SciPost Phys. \textbf{14}, 114 (2023). arXiv:2208.11584 [quant-ph].

\bibitem{Guigues2026}
L. Guigues, ``Is Nature Playing the Gumbel-Max Trick? Emergence of the Born Rule from Thermal Detector Races,'' preprint (2026), \href{https://www.researchgate.net/publication/408621874}{ResearchGate}.

\bibitem{AertsSassoli2015a}
D. Aerts and M. Sassoli de Bianchi, ``The unreasonable success of quantum probability I: Quantum measurements as uniform fluctuations,'' J. Math. Psychol. \textbf{67}, 51--75 (2015).

\bibitem{Feller}
W. Feller, \emph{An Introduction to Probability Theory and Its Applications}, Vol. II, 2nd ed., Wiley, New York (1971).

\bibitem{Bell1966}
J. S. Bell, ``On the problem of hidden variables in quantum mechanics,'' Rev. Mod. Phys. \textbf{38}, 447--452 (1966).

\bibitem{KochenSpecker1967}
S. Kochen and E. P. Specker, ``The problem of hidden variables in quantum mechanics,'' J. Math. Mech. \textbf{17}, 59--87 (1967).

\bibitem{Bell1964}
J. S. Bell, ``On the Einstein Podolsky Rosen paradox,'' Physics Physique Fizika \textbf{1}, 195--200 (1964).

\bibitem{Muga2008}
J. G. Muga, R. Sala Mayato and \'I. L. Egusquiza (eds.), \emph{Time in Quantum Mechanics}, Vol. 1, 2nd ed., Lecture Notes in Physics \textbf{734}, Springer, Berlin (2008).

\bibitem{Sassoli2012}
M. Sassoli de Bianchi, ``Time-delay of classical and quantum scattering processes: a conceptual overview and a general definition,'' 
Cent. Eur. J. Phys. \textbf{10}, 282--319 (2012).

\bibitem{Gleason1957}
A. M. Gleason, ``Measures on the closed subspaces of a Hilbert space,'' J. Math. Mech. \textbf{6}, 885--893 (1957).

\bibitem{SassoliGleason}
M. Sassoli de Bianchi, ``Why qubits are exceptional in Gleason's theorem: a Bloch-space perspective,'' arXiv:2603.07745 [quant-ph] (2026).

\bibitem{DelSanto2026}
F. Del Santo, ``Schr\"odinger's unpublished hidden-variable model in the 1944-45 debate over the `Collapse of Determinism','' arXiv:2610.20752 (2026).

\bibitem{Kingman}
J. F. C. Kingman, \emph{Poisson Processes}, Clarendon Press, Oxford (1993).

\bibitem{Aerts2009}
D. Aerts, ``Quantum structure in cognition,'' J. Math. Psychol. \textbf{53}, 314--348 (2009).

\bibitem{BusemeyerBruza2012}
J. R. Busemeyer and P. D. Bruza, \emph{Quantum Models of Cognition and Decision}, Cambridge University Press, Cambridge (2012).

\bibitem{Devroye}
L. Devroye, \emph{Non-Uniform Random Variate Generation}, Springer, New York (1986).

\bibitem{Billingsley}
P. Billingsley, \emph{Probability and Measure}, 3rd ed., Wiley, New York (1995).



\end{thebibliography}
\end{document}